# Shape-Engineered Field-Free Voltage-Controlled Magnetic Tunnel Junction Entropy Source

Jordan Athas[1], Eleonora Raimondo[2], Christian Duffee[1], Noraica Davila Melendez[3], Jordan A. Katine[3], Giovanni Finocchio[4], Pedram Khalili Amiri[1,5*]

[1]Department of Electrical and Computer Engineering, Northwestern University, 2145 Sheridan Road, Evanston, 60208, IL, USA.

[2]Istituto Nazionale di Geofisica e Vulcanologia, Rome, 00143, Italy.

[3]Western Digital Corporation, 5601 Great Oaks Pkwy, San Jose, 95119, CA, USA.

[4]Department of Mathematical and Computer Sciences, Physical Sciences and Earth Sciences, University of Messina, Piazza Pugliatti, Messina, 98166, Italy.

[5]Applied Physics Program, Northwestern University, 2145 Sheridan Road, Evanston, 60208, IL, USA.

*Corresponding author: pedram@northwestern.edu

## Abstract

Compact physical random number generators are important for hardware security, probabilistic algorithms, and emerging unconventional computing systems. Voltage-controlled magnetic tunnel junctions (V-MTJs) offer a route to low-energy, time-gated entropy generation, but previous implementations required externally applied magnetic fields, limiting integration into scalable on-chip arrays. Here we demonstrate that V-MTJ nanopillar shape can replace external magnetic biasing, enabling a magnetic-field-free V-MTJ entropy source through engineered in-plane shape-induced anisotropy. By patterning perpendicularly magnetized V-MTJs into an 80 × 40 nm elliptical geometry, we introduce a uniaxial in-plane anisotropy that modifies the voltage-driven relaxation pathway during energy barrier suppression. Simulations show that the elliptical geometry reaches symmetric stochastic switching faster and at lower voltage than circular devices, while supporting field-free precessional dynamics that are absent in the circular geometry. Experimentally, 20 pairs of elliptical and circular devices, fabricated in close proximity on the same wafer, show that elliptical devices produce lower bitstream bias under identical field-free pulsing conditions. Combined with a lightweight linear-feedback shift-register-inspired conditioning circuit, the elliptical devices achieve 97% accuracy on the NIST SP 800-22 statistical test suite. The measured bitstreams provide probabilistic computing performance comparable to pseudorandom generators while substantially reducing the estimated transistor count.

# 1 Introduction

Random number generation (RNG) is a central function in modern information processing[1-3]. High-quality random bitstreams are required for cryptography, hardware security, stochastic computing, randomized algorithms, Monte Carlo methods, probabilistic inference, and emerging unconventional computing architectures[4-9]. As these applications move toward increasingly parallel and energy-constrained hardware, the RNG itself can become a limiting component. Pseudorandom number generators (PRNGs) implemented in complementary metal-oxide-semiconductor (CMOS) logic can provide high statistical quality, but their deterministic operation requires digital state storage and update circuitry that can become costly when many independent random sources are needed in parallel[9-11]. Physical RNGs provide an alternative by converting intrinsic device-level fluctuations into random bitstreams, but practical implementations must simultaneously satisfy several requirements: compact footprint, high bit rate, low energy dissipation, stable operation across devices, and compatibility with dense on-chip integration[12,13].

Spintronic devices are promising candidates for compact physical entropy generation because magnetic states can be electrically read, integrated with CMOS circuits, and scaled to nanometer dimensions. Several magnetic tunnel junction (MTJ)-based RNGs have been demonstrated using thermally unstable nanomagnets, spin-transfer torque (STT) switching, and spin-orbit torque (SOT) switching[1,14-20]. In thermally unstable MTJs, commonly referred to as stochastic MTJs (sMTJs), the energy barrier is reduced so that the magnetization thermally fluctuates spontaneously between resistance states. This approach can generate physical entropy continuously, but the fluctuation rate and bias are highly sensitive to device dimensions, material parameters, and manufacturing variations[10,21,22]. Current-driven stochastic switching provides another route to entropy generation, but typically requires additional digital-to-analog conversion circuitry, with current densities large enough to raise concerns regarding energy consumption, device variability, and long-term reliability[18,23]. These trade-offs motivate alternative magnetic entropy sources that can be time-gated, voltage-controlled, and operated without relying on large write currents or finely tuned near-zero energy barriers. A summary of representative spintronic RNG approaches and their operating requirements is provided in Supplementary Note 1 and Table S1.

Voltage-controlled magnetic anisotropy (VCMA) provides such a mechanism. In CoFeB/MgO-based MTJs, an electric field applied across the tunnel barrier can modify the interfacial perpendicular magnetic anisotropy (PMA) of the free layer through the VCMA effect[24-27]. Importantly, the presence of a perpendicular anisotropy contribution does not necessarily imply a perpendicular equilibrium easy axis, which is determined by the balance between interfacial anisotropy and other contributions to the magnetic energy landscape[28]. Perpendicular-easy-axis CoFeB/MgO MTJs can be realized when the effective perpendicular anisotropy is sufficient to stabilize the magnetization normal to the film plane[29]. For the perpendicular-easy-axis V-MTJs considered here, application of a sufficiently large voltage pulse reduces the effective perpendicular anisotropy of the free layer, driving the magnetization away from its equilibrium out-of-plane orientation and toward the film plane[30]. When the voltage pulse is removed, the effective perpendicular anisotropy is restored and the out-of-plane parallel and antiparallel states again become energetically stable. Because the magnetization is near the in-plane region when the perpendicular energy barrier is restored, thermal fluctuations influence whether it relaxes into the parallel or antiparallel state[1,6,31]. Repeated voltage pulses therefore generate a sequence of stochastic resistance states that can be read as random bits. This voltage-gated process provides on-demand entropy without requiring the device to remain thermally unstable at rest, making voltage-controlled magnetic tunnel junctions (V-MTJs) attractive for fast, compact, and electronically controlled RNG. Thus, the stochastic switching mechanism employed here requires a perpendicular easy axis at zero voltage, providing stable parallel and antiparallel states, together with voltage-induced suppression of the effective perpendicular anisotropy during the write pulse.

A key limitation of previous V-MTJ RNGs is the need for an externally applied magnetic field. In field-assisted operation, the magnetic field can compensate internal asymmetries, such as residual dipolar fields from the reference layer, and can also provide an in-plane axis about which the magnetization precesses when the PMA is suppressed[6,32]. However, external magnetic biasing is incompatible with dense on-chip arrays and limits the scalability of V-MTJ entropy sources. Removing this field requirement is therefore essential for practical integration and requires an internal symmetry-breaking mechanism that can guide field-free relaxation while preserving stable perpendicular states at rest.

Shape anisotropy and geometric engineering have previously been explored in a variety of spintronic devices, including in-plane STT-MTJs[33,34] and perpendicular SOT devices[35-38]. Here, we instead exploit shape-induced in-plane anisotropy within a voltage-controlled stochastic switching regime to engineer the transient magnetization dynamics of a perpendicularly stable V-MTJ. By patterning V-MTJs into an 80 × 40 nm elliptical geometry, we break the in-plane rotational symmetry of the nanopillar and introduce a uniaxial in-plane shape anisotropy. This geometry modifies the field-free energy landscape during voltage-induced barrier suppression, providing a preferred in-plane relaxation axis that enables faster relaxation toward symmetric stochastic switching than circular devices fabricated from the same material stack. Micromagnetic simulations show that the elliptical geometry supports a field-free precessional regime and reaches switching probabilities near 50% at lower voltage and shorter pulse duration than circular devices. Experimentally, we compare 20 adjacent elliptical and circular device pairs and show that the elliptical devices consistently produce switching probabilities closer to 50% and lower bitstream bias under identical field-free pulsing conditions.

The resulting physical entropy source is combined with a lightweight linear feedback shift register (LFSR)-inspired conditioning circuit to produce statistically robust random bitstreams. The conditioning circuit does not replace the physical entropy source; rather, it mixes the V-MTJ output in time to reduce residual bias and short-range correlations without requiring large arrays of matched entropy cells or throughput-reducing XOR debiasing. With a 16-bit LFSR-inspired conditioner, the field-free elliptical V-MTJ RNG achieves 97% accuracy on the NIST statistical test suite. As a system-level demonstration, we use the measured V-MTJ bitstreams in probabilistic computing benchmarks based on probabilistic bits (p-bits), which are binary stochastic units, and probabilistic dits (p-dits), which generalize p-bits to multi-state variables[39]. In these benchmarks, the shape-engineered entropy source achieves solution quality comparable to larger PRNGs while requiring substantially fewer estimated transistors. These results establish shape-engineered V-MTJs as compact, field-free physical entropy sources for scalable hardware random number generation.

## 2 Results

### 2.1 Field-free V-MTJ entropy generation

The field-free entropy source used in this work is a perpendicular V-MTJ patterned into an elliptical nanopillar geometry. Fig. 1a shows the V-MTJ stack, which consists of a synthetic antiferromagnetic reference layer, MgO tunnel barrier, and CoFeB free layer selected to retain PMA while allowing efficient voltage-controlled modulation of the free layer anisotropy[24,25,29,40]. Devices were patterned into 80 × 40 nm elliptical nanopillars and compared with 50 nm circular control devices fabricated from the same material stack and on the same wafer. Fabrication and stack composition details are provided in the Methods section.

Random bit generation is achieved by using voltage pulses to transiently suppress the PMA energy barrier separating the parallel (P) and antiparallel (AP) magnetic states[30,41,42]. At zero applied voltage, the free layer is bistable, and the P and AP states can be distinguished by their low- and high-resistance values. During a sufficiently large voltage pulse, the effective PMA is reduced such that the perpendicular anisotropy becomes weaker than the competing shape and demagnetization energies. In this transient state, the magnetization moves away from the out-of-plane easy axis and relaxes toward the in-plane region. When the voltage pulse is removed, the PMA is restored and the out-of-plane P and AP states again become stable. Because the magnetization is in the sample plane when the barrier is restored, thermal fluctuations determine whether the free layer relaxes into the P or AP state. Repeating this voltage-pulse and readout cycle therefore produces a stochastic sequence of resistance states that can be converted into random bits, as illustrated in Fig. 1b.

The central challenge for field-free operation is that, in the absence of an applied magnetic field, the magnetization must still be driven through a relaxation pathway that produces approximately symmetric probabilities for the two final states. Previous V-MTJ RNG demonstrations used external magnetic fields to compensate for internal device asymmetries and to provide an in-plane precessional axis during voltage-induced barrier suppression[1,6,30,31]. In this work, the external magnetic field is replaced by shape-induced uniaxial in-plane anisotropy. The elliptical device shape introduces a uniaxial in-plane anisotropy field that modifies the field-free energy landscape during the voltage pulse[43-45], providing an internal axis that guides the magnetization dynamics while preserving perpendicular bistability at rest.

In the remainder of this paper, this RNG concept is evaluated across three levels: simulated geometry-dependent switching dynamics, paired experimental measurements on adjacent elliptical and circular V-MTJs, and a complete RNG architecture using lightweight digital conditioning.

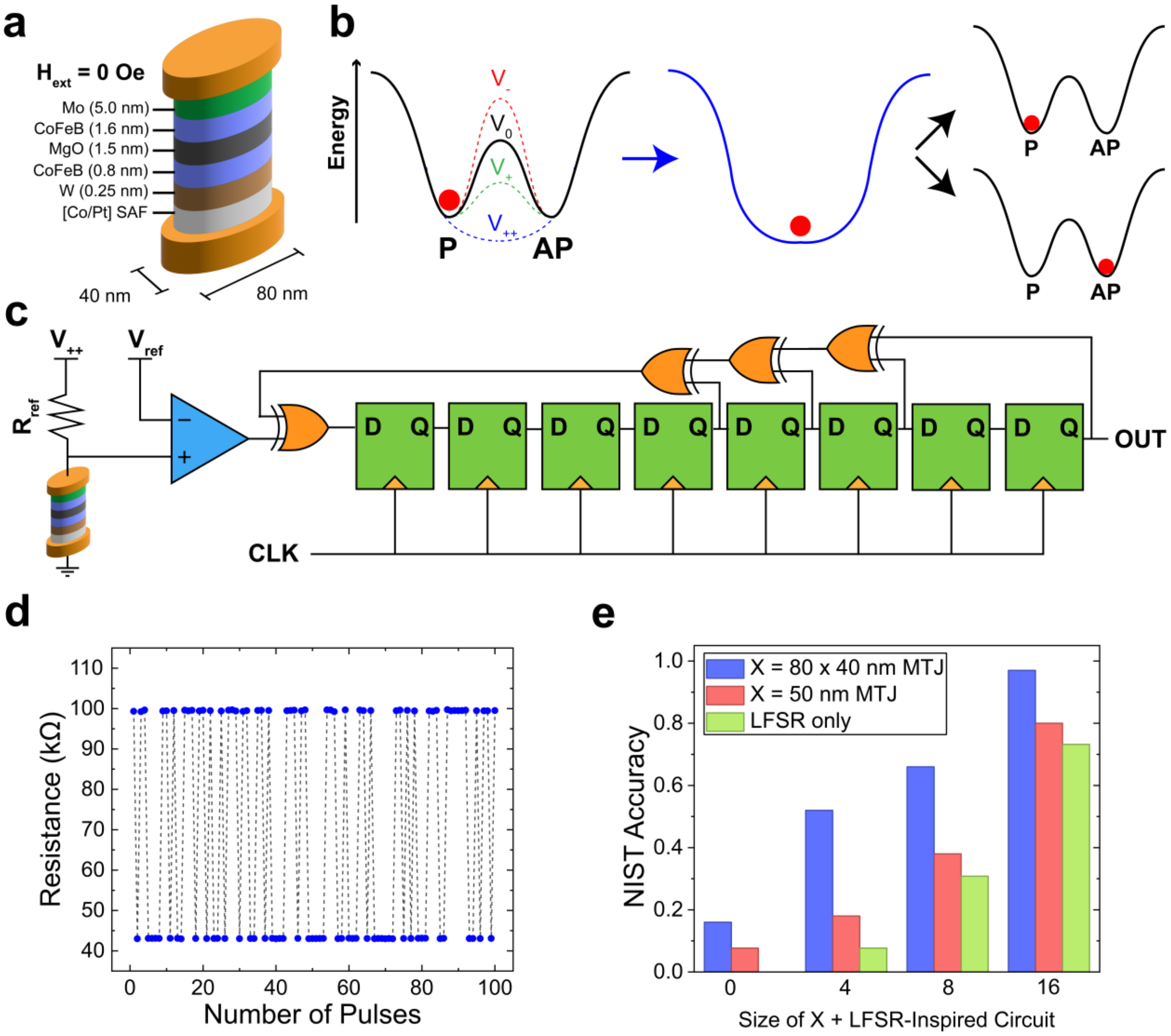

**Fig. 1 Voltage-controlled elliptical perpendicular magnetic tunnel junction as a field-free random number generator.** **a** Schematic of the 80 × 40 nm V-MTJ entropy source, operated without an externally applied magnetic field. **b** Field-free voltage-controlled random bit generation mechanism. A voltage pulse suppresses the perpendicular anisotropy energy barrier, allowing the free layer magnetization to move toward an in-plane configuration. When the pulse is removed, the energy barrier is restored, and thermal fluctuations determine whether the device relaxes into the parallel or antiparallel state. **c** RNG architecture combining the V-MTJ entropy source with a lightweight LFSR-inspired conditioning circuit. The V-MTJ provides physical entropy, while the digital circuit mixes the measured

output in time to reduce residual bias and correlation. **d** Representative experimentally generated random bitstream from a field-free elliptical V-MTJ. A voltage of 2.2 V at 10 ns duration was applied. **e** NIST SP 800 statistical-test accuracy for raw elliptical and circular V-MTJ bitstreams and for V-MTJ outputs conditioned with 4-, 8-, and 16-bit LFSR circuits. The 80 × 40 nm elliptical V-MTJ with 16-bit conditioning achieves 97% statistical accuracy, outperforming the circular control device and the LFSR-only digital control.

## 2.2 Geometry-driven switching dynamics in micromagnetic simulations

To understand how device geometry modifies the field-free voltage-driven relaxation pathway, we simulated the stochastic switching dynamics of 80 × 40 nm elliptical and 50 nm circular V-MTJs under zero applied magnetic field. The devices were initialized in the P state and subjected to voltage pulses with varying amplitude and duration. For each operating condition, the final magnetic state was recorded over repeated trials to extract the switching probability, $P_{SW}$. The Landau-Lifshitz-Gilbert equation, thermal fluctuation treatment, VCMA implementation, and material parameters used in the micromagnetic simulations[46,47] are provided in Supplementary Note 2 and Table S2.

Fig. 2a shows the simulated $P_{SW}$ phase map for the 80 × 40 nm elliptical V-MTJ. The elliptical geometry exhibits a broad field-free stochastic switching window in which $P_{SW}$ approaches 0.5, corresponding to balanced relaxation into the P and AP states. At lower voltages, the PMA barrier is not sufficiently suppressed, and the magnetization remains near its initial out-of-plane orientation, producing negligible switching. As the voltage is increased, the PMA is reduced enough for the magnetization to move toward an in-plane orientation during the pulse[24,25,41,42]. In this regime, the uniaxial in-plane shape anisotropy provides an internal axis that guides the relaxation pathway and allows the device to approach symmetric stochastic switching without an external magnetic field. At specific voltages and shorter pulse durations, the elliptical device exhibits an oscillatory band in $P_{SW}$, consistent with field-free precession driven by the in-plane shape anisotropy[30,32]. Although both geometries experience demagnetization fields that favor in-plane magnetization when PMA is suppressed, the circular device remains approximately rotationally symmetric within the film plane. The elliptical device breaks this symmetry, producing a uniaxial in-plane shape anisotropy that defines a preferred relaxation and precessional axis[43,45]. Additional magnetization trajectories corresponding to these dynamical regimes are provided in Supplementary Note 3 and Fig. S1.

The corresponding phase map for the 50 nm circular V-MTJ is shown in Fig. 2b. In contrast to the elliptical device, the circular geometry does not exhibit a clear precessional band under the same field-free simulation conditions. Instead, the transition from low $P_{SW}$ to balanced stochastic switching is more gradual and occurs only at larger voltage amplitudes and longer pulse durations. This difference reflects the absence of a geometry-defined uniaxial in-plane anisotropy axis in the circular device. This slower response can also be understood based on the analytical macrospin limit. For an ideal circular free layer under zero applied field, the deterministic macrospin LLG equation predicts that, when VCMA suppresses the effective perpendicular anisotropy sufficiently to favor an in-plane orientation, the magnetization approaches the film plane asymptotically rather than reaching it within a finite time (Supplementary Note 4). Finite-time evolution into the stochastic switching regime therefore depends strongly on thermal fluctuations in the circular geometry. By breaking the in-plane rotational symmetry, the elliptical geometry introduces a uniaxial in-plane anisotropy field that modifies this relaxation pathway and supports the faster precessional dynamics observed in Fig. 2a. The absence of a comparable precessional regime in the circular geometry is further supported by the circular-device phase diagram and magnetization trajectories in Supplementary Note 3 and Fig. S2.

The difference between the two geometries is further highlighted by the $P_{SW}$ curves in Fig. 2c, d. For the elliptical V-MTJ, $P_{SW}$ rapidly approaches the ideal 0.5 value for all simulated voltage amplitudes above the threshold, reaching balanced stochastic switching within only a few nanoseconds (Fig. 2c). Increasing the voltage only slightly reduces the time required to reach this balanced regime. By contrast, the circular V-MTJ shows substantially slower dynamics (Fig. 2d). At lower voltage, the circular device remains far below $P_{SW} = 0.5$ even for 10 ns pulses, and higher voltages are required to approach balanced switching within the same time window. Full micromagnetic simulations show the same geometry-dependent trend, with the elliptical device reaching $P_{SW} \approx 0.5$ at shorter pulse durations than circular devices and exhibiting precessional features associated with the shape-defined in-plane anisotropy (Supplementary Note 5 and Fig. S3). To separate the influence of aspect ratio from differences in device area and magnetic volume, additional simulations were performed in which the aspect ratio was systematically varied from 1:1 to 2:1 while maintaining an approximately constant free layer area. Increasing the aspect ratio progressively introduces more closely spaced precessional bands and enables the $P_{SW} \approx 0.5$ regime to be reached at lower applied voltages. Because the lateral area and magnetic volume are approximately conserved across these simulations, this systematic evolution supports the attribution of the enhanced field-free dynamics to broken in-plane rotational symmetry and the resulting shape anisotropy, rather than differences in device size. These results are shown in Supplementary Note 6 and Fig. S4.

Together, the original geometry comparison and fixed-area aspect ratio sweep show that breaking the in-plane rotational symmetry introduces a uniaxial in-plane shape anisotropy that modifies the field-free VCMA switching energy landscape and accelerates relaxation toward the stochastic switching regime. The precessional dynamics observed in the elliptical phase map provide additional evidence that the device geometry acts as an internal rotational symmetry-breaking mechanism, replacing the role normally played by an externally applied magnetic field in previous VCMA switching demonstrations[1,6,31]. Having established the simulated geometry-dependent mechanism, we next verify experimentally that the fabricated elliptical and circular V-MTJ devices retain comparable perpendicular bistability and VCMA response.

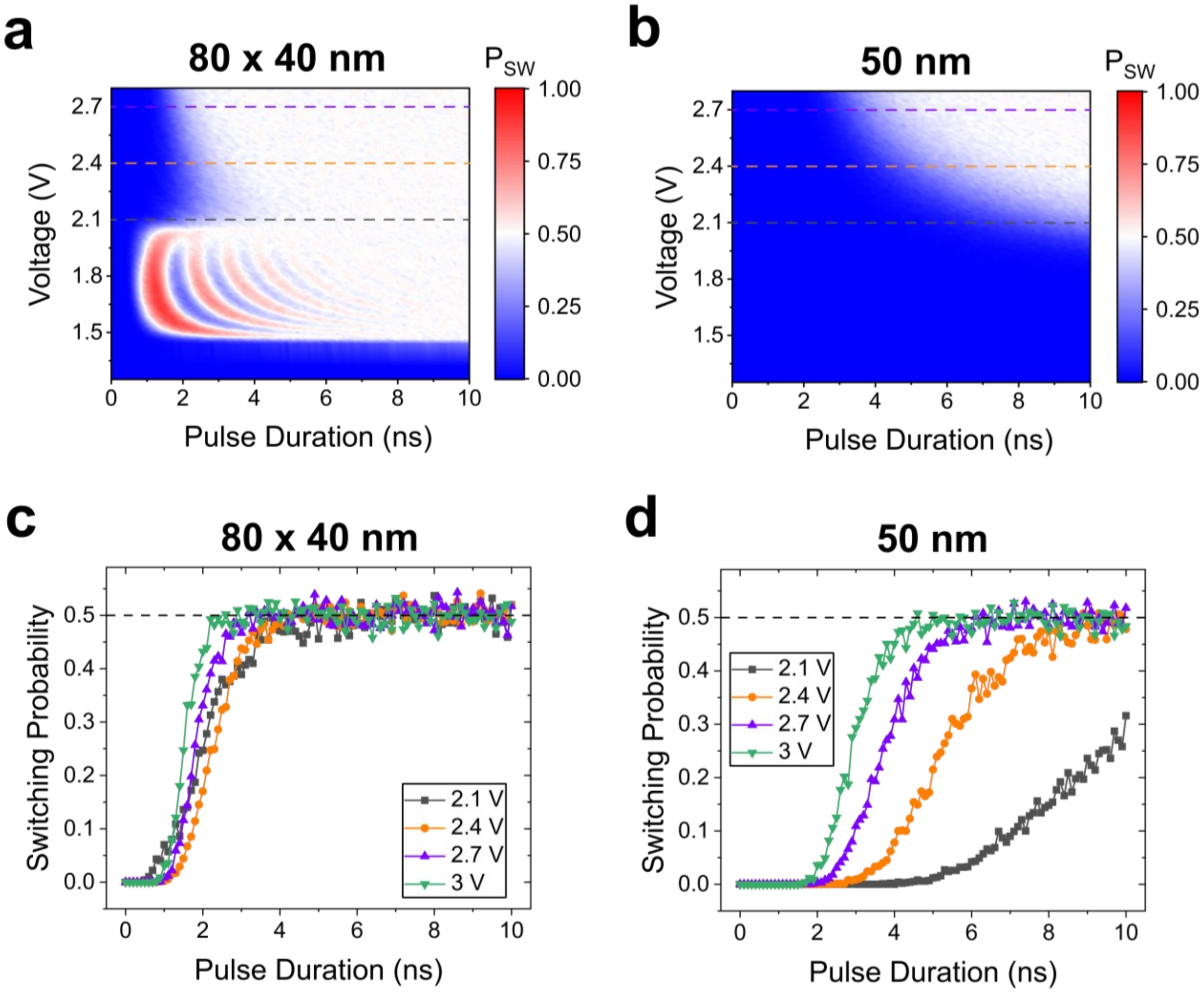

**Fig. 2 Geometry-dependent field-free switching dynamics in simulated V-MTJs. a** Simulated $P_{SW}$ phase map for an 80 × 40 nm elliptical V-MTJ under zero externally applied magnetic field. The color scale represents $P_{SW}$ as a function of voltage-pulse amplitude and pulse duration. The elliptical geometry exhibits a broad stochastic switching region near $P_{SW} = 0.5$ and an oscillatory band at specific voltages and short pulse durations, consistent with field-free precessional dynamics driven by uniaxial in-plane shape anisotropy. **b** Corresponding phase map for a 50 nm circular V-MTJ under identical field-free simulation conditions. The circular device lacks a comparable precessional band and reaches balanced switching only at larger voltages or longer pulse durations. The colored dashed lines correspond to the applied voltages in the following subfigures. **c** Simulated $P_{SW}$ versus pulse duration for the 80 × 40 nm elliptical V-MTJ at different voltage amplitudes, showing rapid convergence toward $P_{SW} \approx 0.5$. **d** Simulated $P_{SW}$ versus pulse duration for the 50 nm circular V-MTJ, showing slower relaxation dynamics and a higher voltage requirement for balanced stochastic switching. For all simulations, devices were initialized in the P state and evaluated over 1000 repeated voltage-pulse trials.

## 2.3 Voltage-controlled perpendicular bistability in fabricated V-MTJ devices

Having established the simulated geometry-dependent switching mechanism, we next experimentally characterize fabricated elliptical and circular V-MTJs to verify that both device geometries retain perpendicular bistability and VCMA modulation. Representative out-of-plane resistance-field hysteresis loops for an 80 × 40 nm elliptical V-MTJ are shown in Fig. 3a. The fabricated elliptical and circular device geometries were additionally characterized by top-view scanning electron microscopy imaging and RA-based estimates of the effective junction dimensions, with both measurements confirming the distinct lateral geometries of the two device populations. These results are shown in Supplementary Note 7 and Fig. S5. At a low read voltage of 1 mV, the device exhibits a square hysteresis loop with distinct low- and high-resistance states, confirming that the elliptical geometry preserves perpendicular magnetic bistability at rest, despite the introduction of uniaxial in-plane shape anisotropy.

The same measurement was performed on 50 nm circular control devices fabricated from the same material stack on the same wafer. As shown in Fig. 3b, the circular V-MTJ also exhibits square resistance-field hysteresis loops with comparable resistance contrast and perpendicular bistability. The hysteresis loops of both geometries exhibit finite field offsets, indicating residual internal magnetic bias associated with reference-layer stray-field and dipolar coupling. To quantify this effect across the device population, we additionally characterize the distribution of coercive field, hysteresis loop offset field, and TMR for the devices used in the subsequent bitstream measurements (Supplementary Note 8 and Fig. S6). The elliptical and circular populations exhibit comparable coercive field and TMR distributions, while median offset field values of approximately -20 Oe and -35 Oe, respectively, confirm the presence of modest residual magnetic bias in both geometries. These residual fields may contribute to device-to-device variations in switching probability and deviations from $P_{SW} = 0.5$, but their presence in both device populations indicates that residual magnetic bias alone does not account for the systematic geometry-dependent switching behavior examined below. Electrical measurement details, including resistance readout and magnetic field sweep conditions, are described in the Methods section.

To confirm VCMA modulation in both geometries, we measured the coercive field as a function of applied DC voltage. Fig. 3c shows that the coercive field decreases approximately linearly with voltage for both elliptical and circular V-MTJs, consistent with VCMA-driven reduction of the free-layer perpendicular anisotropy. The comparable slopes of the coercivity-voltage trends indicate similar VCMA response in the two device geometries, as expected for devices fabricated from the same material stack[40]. These results confirm that the elliptical device does not achieve field-free stochastic switching by losing perpendicular stability or by exhibiting an anomalously different VCMA response. Rather, both geometries retain voltage-controlled perpendicular bistability, allowing the following paired-device measurements to directly probe how the elliptical shape modifies field-free stochastic switching dynamics.

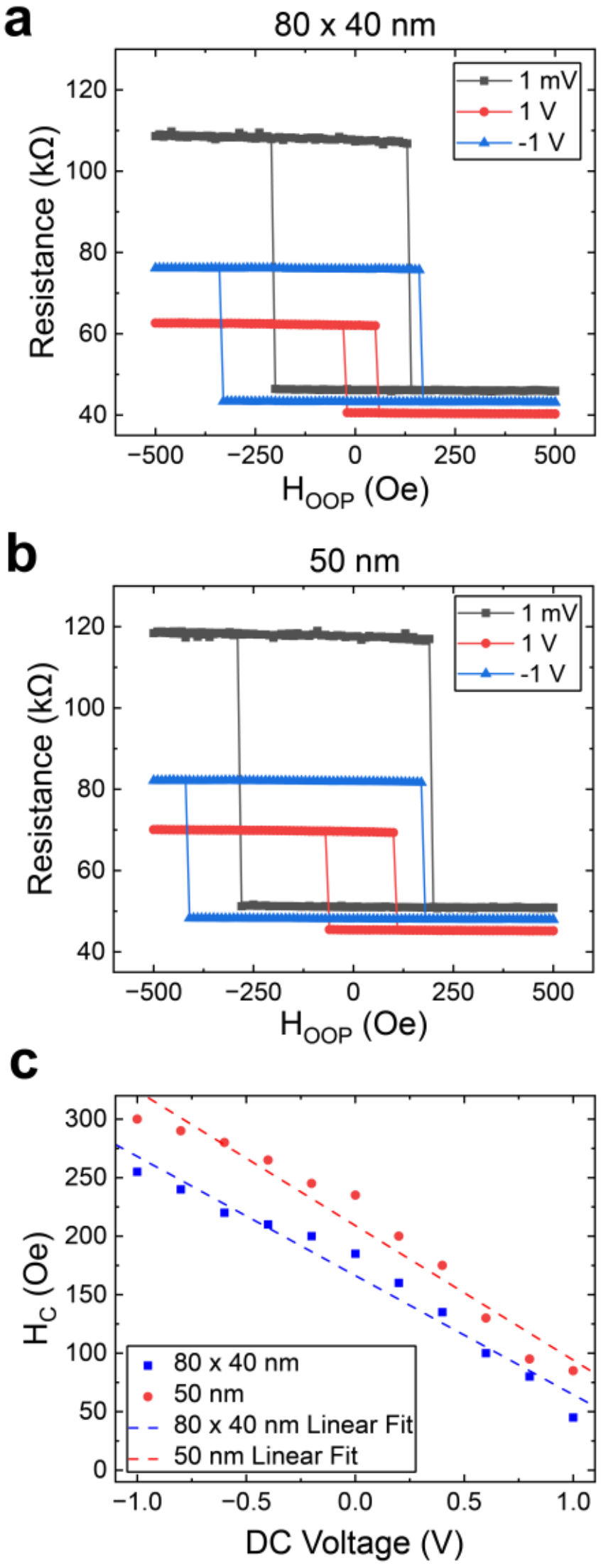

**Fig. 3 Perpendicular bistability and VCMA response in fabricated V-MTJs.** **a** Representative out-of-plane resistance-field hysteresis loops for an 80 × 40 nm elliptical V-MTJ measured at read biases of 1 mV, +1 V, and -1 V. The square hysteresis loops and distinct resistance states confirm perpendicular bistability of the elliptical device. **b** Corresponding resistance-field hysteresis loops for a 50 nm circular V-MTJ fabricated from the same material stack, showing comparable bistability and resistance contrast. **c** Coercive field as a function of applied DC voltage for 80 × 40 nm and 50 nm V-MTJs. The approximately linear decrease in coercive field with voltage confirms VCMA in both geometries, while the comparable slopes indicate similar VCMA response for devices fabricated from the same stack.

## 2.4 Experimental verification of shape-dependent magnetization dynamics

To experimentally examine the influence of device geometry on the field-free magnetization dynamics, the $P_{SW}$ was measured under magnetic fields applied along two orthogonal in-plane directions. At each field value, 1,000 consecutive voltage pulses at 2.2 V and 10 ns in duration were applied. In Fig. 4a, the field is applied along either the long $(x)$ or short $(y)$ axis of the elliptical V-MTJ. Application of the in-plane field along the short axis strongly modifies the switching probability, with $P_{SW}$ decreasing toward zero before increasing at larger field magnitudes. In contrast, when the field is applied along the long axis, $P_{SW}$ remains near 0.5 over much of the measured field range. This pronounced directional dependence is consistent with the in-plane shape anisotropy introduced by the elliptical geometry.

In Fig. 4b, the same measurement is performed on the circular V-MTJ using two orthogonal in-plane field orientations along the same $(x)$ and $(y)$ axes. In both directions, the $P_{SW}$ is near zero around zero applied field and increases with increasing field magnitude. The similar response along the two orthogonal directions contrasts with the pronounced anisotropic response of the elliptical device and is consistent with the absence of geometry-defined in-plane anisotropy in the nominal circular control device.

The influence of lateral geometry is also apparent in the field-free pulse duration dependence. Fig. 4c shows the $P_{SW}$ measured as a function of pulse duration at an applied voltage of 2.6 V and zero external magnetic field. The elliptical V-MTJ exhibits a pronounced oscillatory dependence of $P_{SW}$ on pulse duration, providing an experimental signature of precessional magnetization dynamics. In contrast, the circular V-MTJ exhibits a gradual increase in $P_{SW}$ toward the stochastic regime without a comparable oscillatory response. The observation of an oscillatory response specifically in the elliptical device provides experimental evidence for the geometry-dependent precessional regime predicted by the simulations in Fig. 2.

Although the experimentally observed pulse duration dependence is qualitatively consistent with the geometry-dependent dynamics predicted by the simulations, the voltage and pulse-width boundaries of the dynamical regimes differ quantitatively. The simulations use nominal device dimensions and material parameters and are intended to identify the underlying geometry-dependent switching regimes rather than reproduce the precise experimental voltage thresholds. In the fabricated devices, variations in junction dimensions, magnetic anisotropy, VCMA efficiency, damping, thermal fluctuations, and residual internal magnetic fields can shift the voltage and pulse duration ranges over which these regimes occur. Consistent with this sensitivity to operating conditions, pronounced oscillatory switching is experimentally resolved in the elliptical device at 2.6 V, whereas the lower operating conditions used for the subsequent RNG measurements produce a smoother approach toward $P_{SW} \approx 0.5$. Importantly, both simulation and experiment exhibit the same qualitative geometry-dependent behavior: the elliptical V-MTJ reaches the stochastic regime more rapidly at lower voltage and supports a precessional response at sufficiently large voltages that is absent in the circular control device.

The higher pulse amplitude used in Fig. 4c was selected to clearly resolve the precessional dynamics over the measured pulse duration range. For the extended RNG described in the following subsection, the devices were instead operated at 2.2 V, corresponding to the minimum pulse amplitude that enabled sustained generation of the 5-million-bit sequences to reduce the likelihood of dielectric degradation and breakdown during repeated pulsing.

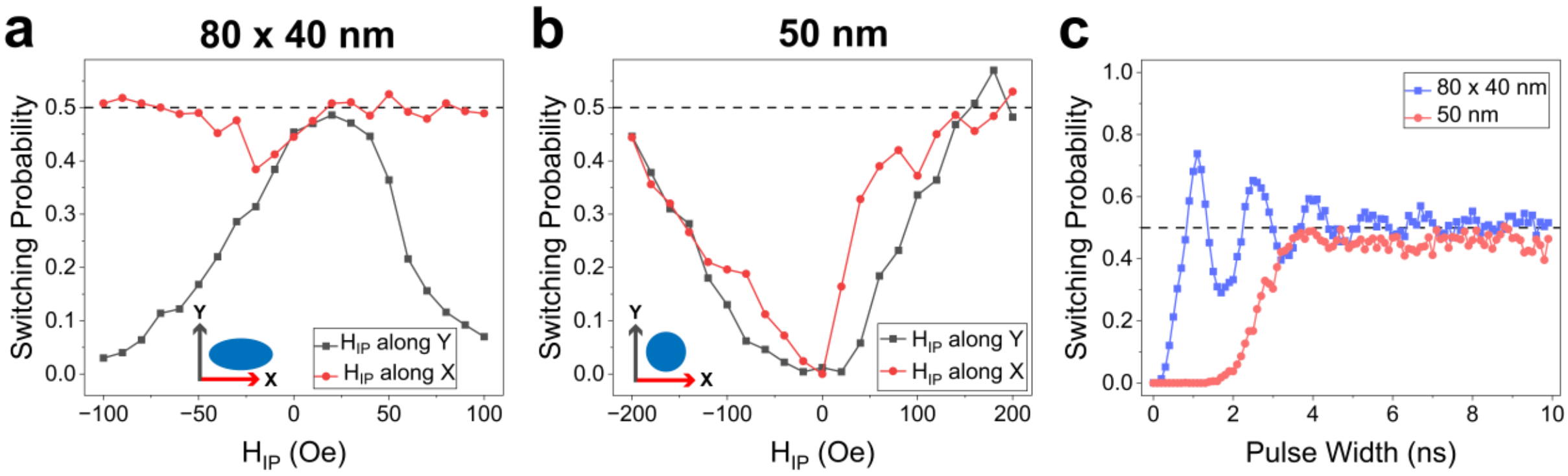

**Fig. 4 Experimental shape-dependent magnetization dynamics. a** $P_{SW}$ of an elliptical V-MTJ as a function of applied in-plane magnetic field along the long $(x)$ and short $(y)$ axes. The device exhibits a pronounced anisotropic response, with $P_{SW}$ strongly suppressed by a field along the short axis while remaining near 0.5 over much of the measured range for a field along the long axis. **b** $P_{SW}$ of a circular V-MTJ under magnetic fields applied along the same orthogonal directions as in **a**. Similar behavior is observed for both orientations, with $P_{SW}$ near zero at zero field and increasing with field magnitude. **c** Field-free $P_{SW}$ as a function of pulse width for representative 80 x 40 nm elliptical and 50 nm circular V-MTJs at 2.6 V. The elliptical device exhibits oscillatory $P_{SW}$ characteristic of precessional dynamics, whereas the circular device shows no comparable oscillatory behavior. The dashed line denotes $P_{SW}$ = 0.5.

## 2.5 Paired-device validation of field-free stochastic bit generation

Having confirmed that both geometries retain perpendicular bistability and comparable VCMA response, we next evaluate how the elliptical geometry affects field-free stochastic bit generation. To control for wafer-scale variation in magnetic properties, we characterized 20 adjacent elliptical and circular V-MTJ pairs fabricated on the same wafer. Each pair consists of an 80 × 40 nm elliptical device and a 50 nm circular device measured under identical electrical conditions and zero externally applied magnetic field.

Fig. 5a shows $P_{SW}$ as a function of pulse duration for a representative paired device measured at a pulse amplitude of 2.2 V. Each data point was computed from 1,000 voltage-pulse trials. The elliptical device approaches balanced stochastic switching within the 10 ns measurement window, reaching $P_{SW}$ close to 0.5. In contrast, the paired circular device remains substantially below $P_{SW}$ = 0.5 under the same pulse conditions, in qualitative agreement with the simulation results, which predict slower field-free relaxation dynamics for the circular geometry.

To evaluate device-to-device reproducibility at a fixed RNG operating point, all 20 paired devices were measured at 2.2 V and 10 ns. For each device, $5 \times 10^6$ voltage-pulse read cycles were used to generate a raw field-free bitstream without digital conditioning. The paired-device comparison in Fig. 5b shows that the elliptical devices produce $P_{SW}$ closer to the ideal 0.5 value than their circular counterparts in 19 of 20 device pairs. The corresponding distribution in Fig. 5c shows a clear shift of the elliptical devices toward balanced stochastic operation, while the circular devices remain more strongly biased toward one state.

We also quantified the raw bitstream bias using

$$Bias = \frac{|N_P - N_{AP}|}{N_P + N_{AP}}, \tag{1}$$

where $N_P$ and $N_{AP}$ are the numbers of P and AP states measured in the bitstream, respectively. A bias of zero corresponds to equal occurrence of P and AP states, while a bias of one corresponds to a fully deterministic output. For the representative device pair, the bias decreases rapidly with pulse duration in the elliptical device, approaching near-zero values within the 10 ns measurement window (Fig. 5d). The circular device, by contrast, retains substantial bias under the same conditions.

It is important to distinguish $P_{SW}$ from the bitstream bias. The $P_{SW}$ value describes the probability that a voltage pulse changes the magnetic state under a specified pulse condition[32,40]. By contrast, the bitstream bias is determined by the steady-state occupancy of the P and AP states during continuous pulse/read operation. Therefore, a device can produce a nearly unbiased bitstream even when $P_{SW}$ is below 0.5, provided that the P → AP and AP → P transition probabilities are approximately balanced. Thus, $P_{SW}$ quantifies transition dynamics, whereas bias quantifies the statistical balance of the generated bitstream.

The same trend, i.e., reduction of bias in the elliptical geometry, is observed across the full 20-device paired dataset. At 2.2 V and 10 ns, the elliptical geometry produces lower bias than the circular geometry in every paired comparison (Fig. 5e). The distribution summary in Fig. 5f confirms that the elliptical devices produce substantially lower raw bitstream bias than circular devices fabricated from the same material stack. Electrical pulse conditions, readout protocols, and bitstream conversion procedures are described in the Methods section.

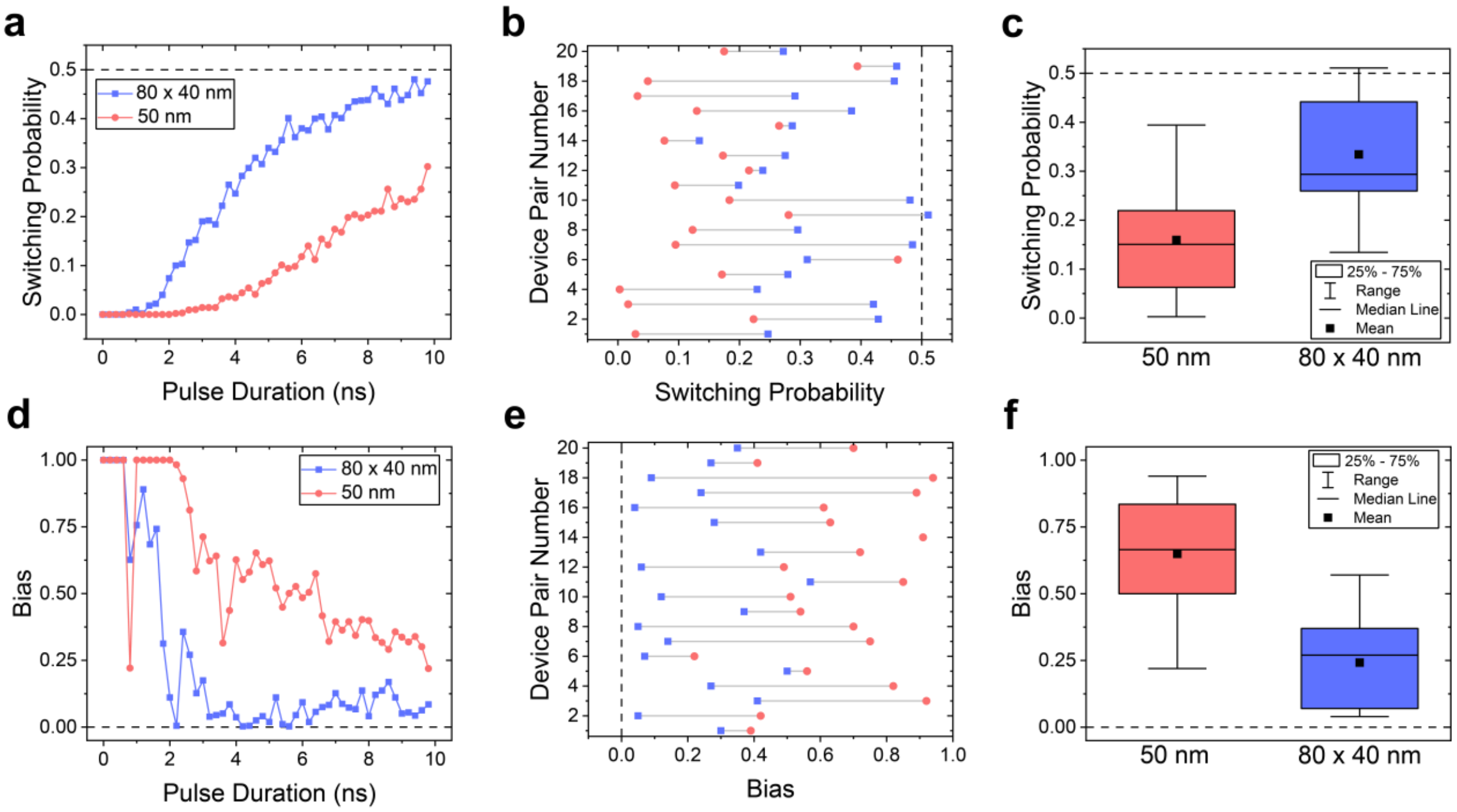

**Fig. 5 Paired-device experimental validation of field-free stochastic bit generation.** **a** Switching probability, $P_{SW}$, as a function of pulse duration for a representative adjacent device pair consisting of an 80 × 40 nm elliptical V-MTJ and a 50 nm circular V-MTJ, measured at 2.2 V and zero applied magnetic field. Each point is calculated from 1,000 voltage-pulse/read cycles. **b** Paired comparison of $P_{SW}$ for 20 adjacent elliptical and circular V-MTJ pairs measured at the fixed RNG operating point of 2.2

V and 10 ns. Each device generated a raw field-free bitstream of $5 \times 10^6$ bits without digital conditioning. **c** Distribution of $P_{SW}$ across the 20 elliptical and circular devices, showing that the elliptical geometry shifts the raw bitstream statistics closer to the ideal value of $P_{SW}$ = 0.5. **d** Bias as a function of pulse duration for the representative device pair in **a**. Bias is defined as $\frac{|N_P - N_{AP}|}{N_P + N_{AP}}$, where $N_P$ and $N_{AP}$ are the numbers of P and AP states in the measured bitstream, respectively. **e** Paired comparison of raw bitstream bias for all 20 adjacent pairs at 2.2 V and 10 ns. **f** Distribution of bias across the 20 circular and elliptical devices, showing reduced raw bitstream bias in the elliptical V-MTJs under identical field-free operating conditions.

To directly characterize the entropy generated by the physical V-MTJ source prior to deterministic conditioning, we further analyzed the raw bitstreams from the 20 paired elliptical and circular devices using Shannon entropy, marginal min-entropy, first-order conditional min-entropy, and temporal autocorrelation (Supplementary Note 10). In Fig. 6a, the elliptical devices exhibit consistently higher Shannon entropy than their paired circular devices, demonstrating that the reduced switching bias translates directly into greater uncertainty in the raw output distribution. The same trend is observed for the single-bit marginal min-entropy in Fig. 6b, which provides a more conservative measure of unpredictability based on the most probable output state.

Because marginal entropy measures do not account for temporal dependence between successive outputs, we additionally calculated the first-order conditional min-entropy, $H_{min}(X_n|X_{n-1})$, from the measured transition probabilities. In Fig. 6c, the elliptical devices retain a higher conditional min-entropy than the circular device, although the reduction relative to the marginal min-entropy indicates that temporal correlations remain in the raw physical output. This behavior is directly quantified by the autocorrelation analysis in Fig. 6d. Here, lag refers to the number of bit positions separating two outputs in the measured sequence, such that a lag of one corresponds to consecutive bits. The median autocorrelation across the elliptical device population is reduced relative to the circular population at short lags and rapidly approaches zero with increasing lag, indicating that the dominant temporal dependence is short-range.

Together, these measurements demonstrate that the improved field-free dynamics of the elliptical V-MTJ translates directly into improved raw RNG quality, with increased marginal entropy and reduced short-range temporal dependence prior to digital post-processing. Although elliptical geometry does not eliminate all residual bias or correlation, it substantially improves the statistical quality of the intrinsic physical bitstream. This improved raw entropy provides the basis for the lightweight LFSR conditioning described in the following section.

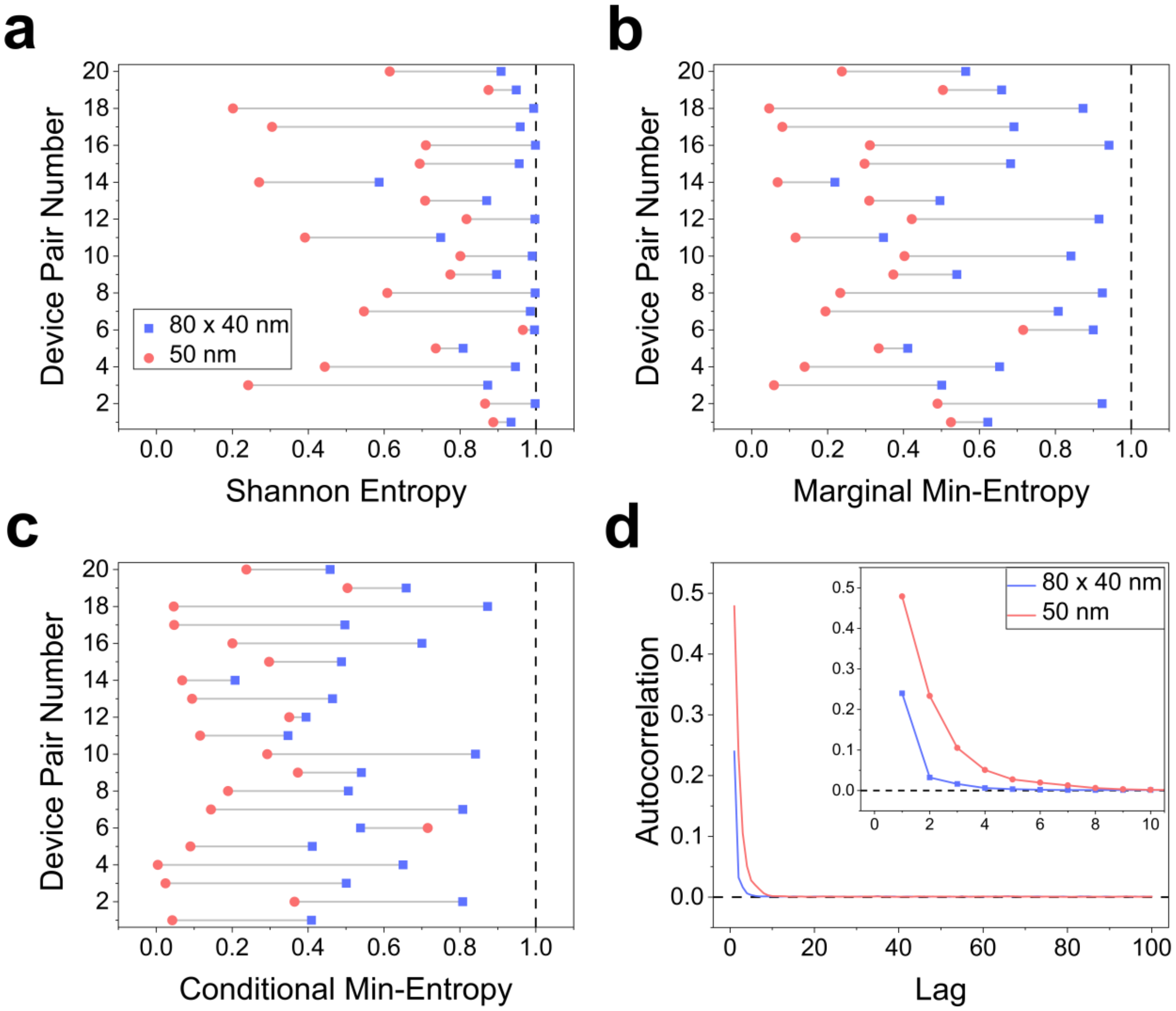

**Fig. 6 Raw entropy and temporal-correlation analysis of paired V-MTJ bitstreams. a** Shannon entropy of the raw bitstreams generated by 20 paired elliptical (80 × 40 nm) and circular (50 nm) V-MTJs. Lines connect devices from the same pair. **b** Single-bit marginal min-entropy calculated from the measured probabilities of 0 and 1 for each raw bitstream. **c** First-order conditional min-entropy accounting for the predictability of each output given the preceding bit. **d** Median autocorrelation coefficient across the 20 devices of each geometry as a function of lag (number of bit positions separating two samples). The inset shows the first 10 lags on an expanded scale. All entropy and autocorrelation metrics are calculated directly from the raw V-MTJ bitstreams prior to LFSR conditioning.

## 2.6 Lightweight digital conditioning and statistical RNG validation

The paired-device measurements show that elliptical V-MTJs provide improved raw field-free entropy compared with circular devices, but the raw bitstreams still contain residual bias and short-range correlations. To convert this improved physical entropy into statistically robust random bitstreams, we combine the V-MTJ output with a lightweight LFSR-inspired conditioning circuit. The proposed architecture is shown in Fig. 1c. The V-MTJ resistance state is first converted into a digital bit using a sense amplifier or comparator. This measured stochastic bit is then injected into a shift-register-based feedback network that mixes the incoming physical entropy over time before producing the conditioned RNG output.

The role of the LFSR-inspired circuit is not to replace the physical entropy source, but to condition it. A standalone LFSR evolves deterministically from its initial state and therefore does not provide physical entropy[48]. In the proposed architecture, the V-MTJ continuously injects measured stochastic bits into the feedback path, so the circuit acts as a compact temporal mixer that reduces residual bias and correlation in the physical bitstream. This approach avoids the need for large arrays of carefully matched MTJs to average out device-level bias and avoids the throughput reduction associated with simple XOR debiasing, where multiple raw bits are combined to produce fewer output bits. A representative field-free output bitstream from the elliptical V-MTJ with LFSR-inspired conditioning is shown in Fig. 1d.

We evaluated the statistical quality of the generated bitstreams using the NIST SP 800 statistical test suite[7]. For each device and conditioning configuration, the generated bitstream was evaluated using 13 statistical tests. We define the NIST statistical-test accuracy of a single device as the fraction of these tests passed. The reported accuracy is the average of this fraction across the 20 measured devices. Additional details of the bitstream generation, conditioning implementation, and NIST scoring procedure are provided in the Methods section.

Fig. 1e compares the NIST statistical-test accuracy of raw circular and elliptical V-MTJ bitstreams, V-MTJ bitstreams conditioned with 4-, 8-, and 16-bit LFSR-inspired circuits, and LFSR-only digital controls. Without conditioning, the raw elliptical V-MTJ produces higher NIST accuracy than the raw circular V-MTJ, consistent with the lower bias and more balanced switching statistics shown in Fig. 5. However, neither device geometry can produce raw bitstreams that pass the full NIST suite.

Introducing LFSR-inspired conditioning systematically improves the NIST accuracy for both device geometries, with the elliptical V-MTJ outperforming the circular device at each conditioner length. This comparison is important because the same digital conditioning circuit is applied to both device types: therefore, the improved statistical performance originates from the higher-quality physical entropy generated by the elliptical geometry. With a 16-bit LFSR-inspired conditioner, the field-free elliptical V-MTJ RNG achieves 97% NIST statistical-test accuracy, exceeding both the circular V-MTJ with identical conditioning and the LFSR-only control.

These results show that shape-engineered V-MTJs and compact digital conditioning act cooperatively. The elliptical geometry improves the raw entropy source, while the LFSR-inspired circuit suppresses remaining bias and correlation without requiring large digital state storage or many physical entropy cells. The resulting architecture preserves field-free, voltage-gated operation while producing statistically validated random bitstreams. In the next section, we evaluate these measured bitstreams in probabilistic computing benchmarks to quantify the system-level impact of compact field-free entropy.

## 2.7 Probabilistic computing benchmarks using measured V-MTJ bitstreams

To evaluate the system-level utility of the field-free V-MTJ RNG, we used experimentally measured bitstreams as entropy sources for probabilistic computing, where random numbers are used to update stochastic variables that collectively sample a computational energy landscape. For the binary probabilistic bit, or p-bit, each stochastic variable $m_i \in \{-1, +1\}$ was updated according to the standard p-bit update rule[1,17],

$$m_i(t+1) = sgn\left[\tanh\left(\frac{I_i(t)}{T}\right) + r_{uni}(-1, +1)\right], \tag{2}$$

where

$$I_i(t) = h_i + \sum_j J_{ij}\, m_j(t). \tag{3}$$

Here, $J_{ij}$ is the programmed interaction weight, $h_i$ is the local bias, $T$ is the computational temperature, and $r_{uni}(-1, +1)$ is a uniformly distributed random number generated from either the measured V-MTJ bitstream or a digital PRNG baseline. Consecutive bits from each entropy source were converted into $r_{uni}(-1, +1)$, so that the measured bitstream directly enters the stochastic term in the p-bit update equation. This update rule follows the form used in previous MTJ-based probabilistic computing demonstrations.

Fig. 7a compares the performance of different entropy sources in a p-bit-based Max-Cut benchmark using a graph instance from the GSET dataset[49]. For a weighted graph, the binary Max-Cut objective is to assign each node to one of two partitions such that the total weight of edges crossing between partitions is maximized. The measured V-MTJ and PRNG bitstreams were used as the random-number input during p-bit updates, and the resulting solution quality was compared across entropy sources. The PRNGs compared are standalone LFSR, Xorshift, and Xoshiro of varying sizes. Details of these PRNGs are included in the Methods section. The conditioned elliptical V-MTJ bitstreams achieve Max-Cut solution quality comparable to larger digital PRNGs.

To interpret the hardware cost axis in Fig. 7a, we estimated the transistor count required for each entropy source. For digital PRNGs, the estimate includes the state registers and combinational feedback or update logic required to generate each random output. For the V-MTJ RNG, the estimate includes the CMOS access, readout, and LFSR-inspired conditioning circuitry. The MTJ nanopillar area is not included in the lateral CMOS transistor-count comparison because the MTJ is much smaller than the supporting CMOS circuitry and can be integrated in the back-end-of-line above the transistor layout. Therefore, the footprint of the V-MTJ RNG is dominated by the required CMOS support circuitry rather than by the MTJ itself. To estimate area, the transistor count for each RNG implementation was converted into an equivalent CMOS footprint using the same technology-node scaling factor (ASAP7)[50] across all compared entropy sources. Under this estimate, the conditioned elliptical V-MTJ RNG reaches PRNG-like Max-Cut solution quality with substantially lower projected CMOS area.

We next evaluated how well the different entropy sources reproduce a target probabilistic distribution. Fig. 7b shows the Kullback-Leibler (KL) divergence[51] between the sampled distribution generated by each entropy source and a reference

Boltzmann distribution for a 20-node weighted Max-Cut problem with uniformly random edge weights. The reference Boltzmann distribution was obtained by exact enumeration of all $2^{20}$ binary states,

$$P_B(x) = \frac{exp[-E(x)/T]}{\sum_x \exp[-E(x)/T]} , \tag{4}$$

where $E(x)$ is the Max-Cut energy of state $x$ and $T$ is the same computational temperature used during sampling. The sampled distribution from each entropy source was then compared with $P_B(x)$ using the KL divergence. Lower KL divergence indicates that the generated samples more accurately reproduce the expected Boltzmann distribution. The elliptical V-MTJ with LFSR-inspired conditioning achieves KL divergence comparable to larger PRNG baselines, showing that the measured field-free entropy can support probabilistic sampling as well as optimization. Details of the graph construction, temperature selection, transistor-count estimates, and bitstream-to-random-number conversion are provided in the Methods section.

Finally, Fig. 7c evaluates the measured bitstreams in a multi-state p-dit benchmark. A p-dit is a probabilistic $d$-dimensional bit that generalizes the binary p-bit from two possible states to $d$ mutually exclusive states[39]. While a p-bit represents a stochastic binary variable $m_i \in \{-1, +1\}$, a p-dit represents a stochastic categorical variable $s_i \in \{1, 2, \ldots, d\}$. The dimension $d$ therefore corresponds to the number of allowed states of the stochastic variable, not to the number of physical dimensions in the device. This representation is useful for optimization problems in which each variable naturally has more than two possible assignments, because it avoids encoding a multi-state variable using multiple binary p-bits[52-54].

We use p-dits to solve a Max-$K$-Cut problem, which generalizes the binary Max-Cut problem by assigning each graph node to one of $K$ possible partitions. In binary Max-Cut, each node is assigned to one of two groups; in Max-$K$-Cut, each node is assigned to one of $K$ groups, and the objective is to maximize the total edge weight between nodes assigned to different groups. In the 6D case shown in Fig. 7c, each graph node is represented by one p-dit with $d = K = 6$, meaning that each node can occupy one of six possible cut partitions. The problem mapping and p-dit update scheme are explained in Supplementary Note 11. As shown in Fig. 7c, the conditioned elliptical V-MTJ bitstreams maintain competitive solution quality in the 6D Max-$K$-Cut benchmark, demonstrating that the proposed RNG can support both binary p-bit updates and multi-state p-dit updates.

Together, these benchmarks connect the device-level improvement in field-free entropy illustrate that V-MTJ RNGs can provide to useful performance in entropy for probabilistic computing workloads using both p-bit and p-dit implementations, while maintaining a compact estimated hardware footprint.

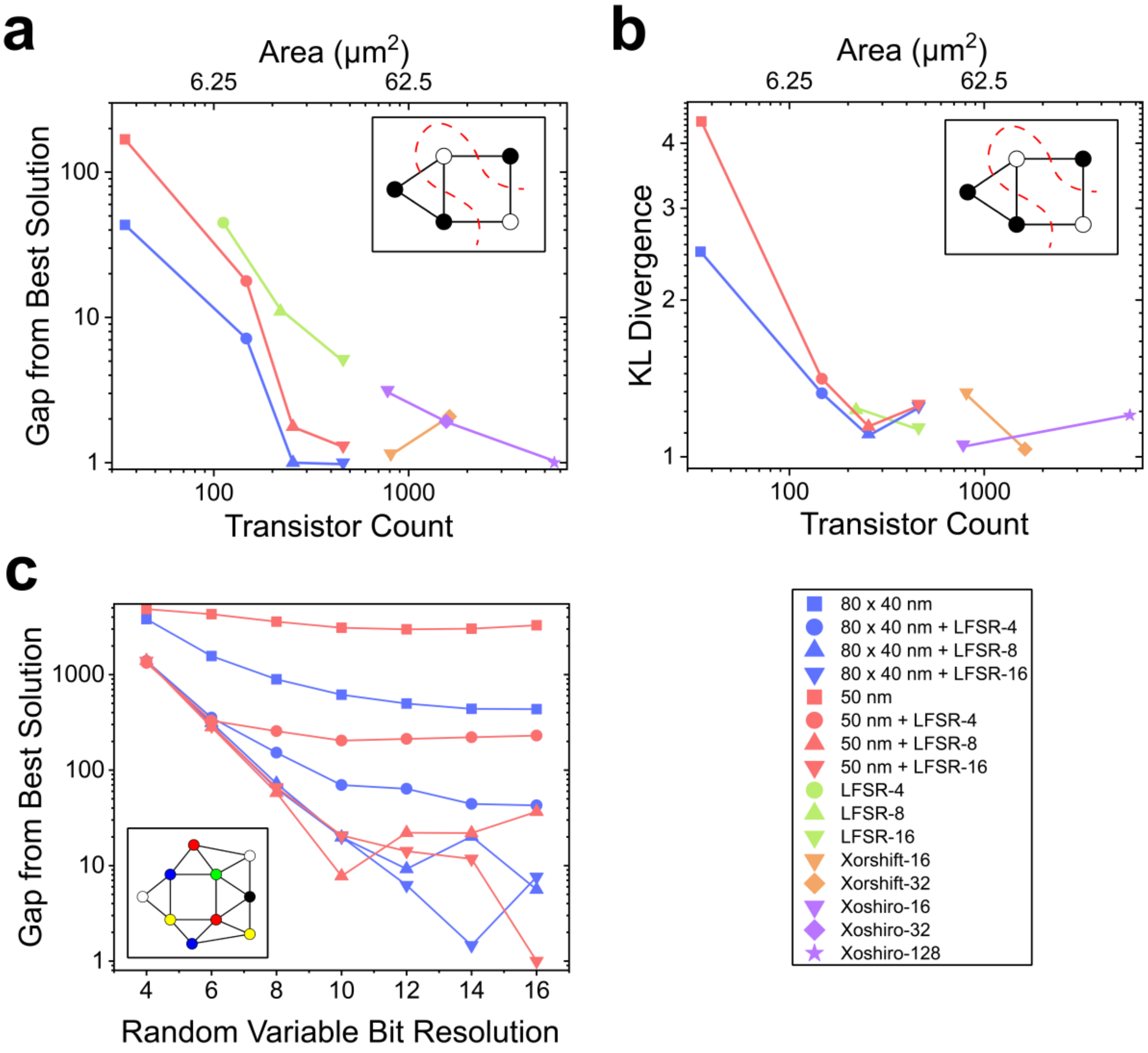

**Fig. 7 Probabilistic computing benchmarks using measured V-MTJ RNG bitstreams. a** Max-Cut solution quality for a p-bit-based solver using different entropy sources, including raw 80 × 40 nm elliptical V-MTJ bitstreams, raw 50 nm circular V-MTJ bitstreams, V-MTJ bitstreams conditioned with 4-, 8-, and 16-bit LFSR-inspired circuits, LFSR-only controls, and digital PRNG baselines. The benchmark uses graph instance G11 from the GSET dataset (800 nodes, 1600 edges). The inset shows an example illustration of a binary Max-Cut problem. The conditioned elliptical V-MTJ RNG achieves solution quality comparable to larger digital PRNGs while requiring a lower estimated transistor count. **b** Kullback-Leibler (KL) divergence between the sampled distribution generated by each entropy source and the reference Boltzmann distribution for a 20-node weighted Max-Cut problem with uniformly random edge weights. The reference distribution was obtained by exact enumeration of all $2^{20}$ binary states. Lower KL divergence indicates closer agreement with the target Boltzmann distribution. **c** Multi-state p-dit benchmark using a Max-$K$-Cut problem with $K = 6$. Each graph node is represented by a 6D p-dit that can occupy one of six possible cut partitions. The inset shows a small-scale illustration of a Max-$K$-Cut problem with $K = 6$, with each color node being a single dimension. The conditioned elliptical V-MTJ bitstreams maintain competitive solution quality in the multi-state benchmark, showing that the field-free V-MTJ RNG can support both binary p-bit and multi-state p-dit probabilistic computing workloads.

## 3 Discussion

The probabilistic computing benchmarks shown in the previous section illustrate one system-level use case for the proposed entropy source. Measured elliptical V-MTJ bitstreams with LFSR-inspired conditioning achieve Max-Cut, Boltzmann sampling, and Max-$K$-Cut performance comparable to much larger digital PRNG baselines, while requiring lower estimated CMOS transistor count. These benchmarks highlight why improving the physical entropy source itself matters in hardware systems requiring many parallel stochastic updates: better raw statistics reduce the digital overhead needed to reach useful computational performance. More generally, the same field-free V-MTJ entropy source could be useful for hardware security, randomized algorithms, Monte Carlo sampling, stochastic computing, and other applications where compact on-chip randomness is needed. Future optimization of the device geometry, pulse conditions, and CMOS readout circuitry may further reduce residual bitstream bias and the amount of digital conditioning required.

The results shown here establish that shape engineering can be a powerful tool in engineering the energy landscape of MTJ-based entropy sources. A key advantage of using shape-engineered perpendicular V-MTJs is that the increased random bit generation rate and lowered bias are achieved purely by geometric means, without modifying the perpendicularly magnetized material stack, which is the preferred choice for nonvolatile memory applications and is already available for integration in CMOS foundry manufacturing processes.

Furthermore, the relative insensitivity of the magnetization relaxation time to the voltage over-drive in elliptical V-MTJs ensures reliable and reproducible high-speed RNG operation, provided the applied pulse voltage exceeds the threshold required for initiating the transition towards the in-plane orientation. This alleviates the need for precise control of the voltage pulse amplitude, which, combined with the high speed of random bit generation, lowered bitstream bias, and substantial reduction of transistor count compared to conventional digital PRNGs, establish elliptical V-MTJs as a promising platform for hardware entropy generation in microelectronics.

## 4 Methods

**Device Fabrication:** MTJ films were deposited on thermally oxidized Si substrates using an ultrahigh-vacuum physical vapor deposition system (Canon ANELVA HC7100). The stack structure consisted of a Co/Pt-based synthetic antiferromagnetic reference layer (SAF) / W (0.25) / $Co_{20}Fe_{60}B_{20}$ (0.9) / MgO (1.5) / $Co_{17.5}Fe_{52.5}B_{30}$ (1.6) / Mo (5), where thicknesses are given in nanometers. Metallic layers were deposited by DC sputtering and MgO was deposited by RF sputtering.

The Co/Pt SAF stabilized the perpendicular magnetization of the reference layer. The W insertion layer promoted the texture transition between the Co/Pt multilayer and the CoFeB fixed layer and acted as a boron sink during annealing. The CoFeB fixed and free layers maintained a 1:3 Co-to-Fe ratio with differing boron concentrations. The fixed layer (20% B) was optimized to promote (001)-textured MgO growth, while the free layer composition was selected to enhance the voltage-controlled magnetic anisotropy response[32,40,55]. A Mo capping layer was included to ensure thermal stability during post-deposition processing[56-58].

After deposition, the wafer was annealed at 400 °C for 30 minutes. MTJs were patterned into nanopillars using electron-beam lithography followed by ion milling.

Circular devices had a nominal diameter of 50 nm, and elliptical devices had nominal lateral dimensions of 80 × 40 nm. Paired circular and elliptical devices were fabricated in proximity on the same wafer to minimize variations in material properties and perpendicular magnetic anisotropy. The resistance–area product, extracted from parallel-state resistance measurements across multiple devices, was approximately 160 $\Omega \cdot \mu m^2$.

**Simulations:** Simulations were performed by numerically solving the Landau-Lifshitz-Gilbert equation at $T$ = 300 K. Circular and elliptical devices were simulated using identical intrinsic magnetic parameters, with geometry-dependent demagnetization factors used to capture the different shape anisotropies. VCMA was modeled by reducing the effective perpendicular magnetic anisotropy during the applied voltage pulse. Square voltage pulses were applied with pulse durations swept up to 10 ns under zero externally applied magnetic field.

For each voltage and pulse duration, 1,000 independent stochastic trials were performed. In each trial, the magnetization was initialized in the $+z$ perpendicular state, a single voltage pulse was applied, and the final magnetization state was recorded. The switching probability was calculated as the fraction of trials ending in the $-z$ state. Full details of the LLG equation, thermal fluctuation model, VCMA implementation, demagnetization factors, and material parameters are provided in Supplementary Table S2.

**Electrical Characterization:** All electrical measurements were performed at room temperature. Resistance states were measured using a low read bias of 1 mV to avoid disturbing the magnetic state. The low- and high-resistance states were assigned to the parallel and antiparallel configurations, respectively. Out-of-plane resistance-field hysteresis loops were measured using a probe station with an electromagnet while sweeping the perpendicular magnetic field between -500 and +500 Oe. Hysteresis loops were measured at 1 mV, +1 V, and -1 V to evaluate voltage-dependent changes in coercivity. The coercive field was extracted from the switching fields of each loop, and the voltage dependence of coercivity was used to confirm VCMA modulation in both geometries.

**Field-free pulse measurements and bitstream generation:** Stochastic switching measurements were performed under zero externally applied magnetic field. Voltage pulses were applied to transiently suppress the free-layer perpendicular anisotropy, and each pulse was followed by a low-bias resistance readout to determine the final magnetic state. Pulse duration sweeps were performed at fixed voltage amplitudes, with each switching-probability point calculated from 1,000 pulse/read trials. For long bitstream measurements, each device was operated at 2.2 V and 10 ns, and $5 \times 10^6$ pulse/read cycles were recorded without digital conditioning. The measured resistance values were converted into binary states using a threshold between the parallel and antiparallel resistance levels. The switching probability was calculated from the fraction of pulse events that changed the device state. The raw bitstream bias was calculated as $Bias = \frac{|N_P - N_{AP}|}{N_P + N_{AP}}$, where $N_P$ and $N_{AP}$ are the numbers of parallel and antiparallel states in the measured bitstream.

**PRNG Overview:** Digital PRNG baselines were included to compare the measured V-MTJ bitstreams against conventional deterministic random number sources. The LFSR baseline uses a shift-register state updated through XOR feedback taps and provides a compact hardware-efficient PRNG with low circuit overhead, but its output is deterministic for a fixed seed. Xorshift updates an internal word state using a sequence of XOR and bit-shift operations, providing a lightweight PRNG with modest logic complexity and larger state space than the LFSR baseline. Xoshiro uses XOR, shift, and rotate operations to improve statistical quality relative to simpler shift-register generators, but requires additional state registers and combinational logic, increasing the estimated transistor count compared with LFSR and Xorshift implementations.

**LFSR-inspired Conditioning and NIST Scoring:** Measured V-MTJ bitstreams were conditioned using LFSR-inspired digital feedback circuits with register lengths of 4, 8, and 16 bits. The feedback networks used external-XOR LFSR tap configurations selected from standard maximal-length feedback polynomials. For the 4-bit conditioner, the taps were bits 4 and 3, corresponding to $x^4 + x^3 + 1$. For the 8-bit conditioner, the taps were bits 8, 6, 5, and 4, corresponding to $x^8 + x^6 + x^5 + x^4 + 1$. For the 16-bit conditioner, the taps were bits 16, 15, 13, and 4, corresponding to $x^{16} + x^{15} + x^{13} + x^4 + 1$.

For each clock cycle, the selected LFSR tap bits were XORed with the measured V-MTJ bit, and the resulting feedback bit was shifted into the register. The same tap configuration was used for elliptical devices, circular devices, and LFSR-only controls at each register length. For the LFSR-only controls, the same feedback networks were operated from nonzero initial seeds but without V-MTJ bit injection. One output bit was produced per input bit, so no bit discarding was performed and throughput was preserved.

The statistical quality of the generated bitstreams was evaluated using the NIST SP 800-22 statistical test suite. For each device and conditioning configuration, a $5 \times 10^6$-bit stream was evaluated using 13 applied statistical tests. The NIST statistical-test accuracy of a single device was defined as the fraction of tests passed. The reported NIST accuracy was calculated by averaging this fraction across the 20 measured devices for each entropy source and conditioning configuration.

**Probabilistic computing benchmarks and transistor-count estimates:** Measured V-MTJ bitstreams and digital PRNG baselines were converted into uniform random numbers for use in p-bit and p-dit updates. Consecutive groups of bits were mapped to unsigned integers and normalized to generate $r_{uni}(0,1)$. Random numbers in the interval $r_{uni}(-1,+1)$ were obtained by applying the transformation $2r_{uni}(0,1) - 1$. For the p-bit benchmarks a random number precision of 16 bits was used with a sequential p-bit update scheme for all entropy sources so that only the random-number source was varied.

For the binary Max-Cut benchmark, measured bitstreams were used to drive p-bit updates for a graph instance (G11) from the GSET dataset. The solver parameters, update schedule, and number of iterations were held fixed across all entropy sources. Solution quality was evaluated from the best cut value obtained during the run and compared across raw V-MTJ bitstreams, conditioned V-MTJ bitstreams, LFSR-only controls, and digital PRNG baselines. For the KL-divergence benchmark, a 20-node weighted Max-Cut problem with uniformly random edge weights was used. The reference Boltzmann distribution was computed by exact enumeration of all $2^{20}$ binary states, and the empirical sampled distribution from each entropy source was compared with this reference distribution using KL divergence. For the multi-state benchmark, p-dits were used to solve a Max-$K$-Cut problem with $K = 6$, where each p-dit represented one graph node with six possible partition assignments.

Transistor-count estimates were used to compare the projected hardware footprint of each entropy source. For digital PRNGs, the count included the state registers and combinational update logic required to generate each random output. Register cost was estimated from the number of D flip-flops required to store the PRNG state, and logic cost was estimated from the number of XOR gates and shift/feedback operations required by each generator. CMOS transistor counts of 18 were used for D flip-flops and 12 for XOR gates. LFSR counts included the required flip-flops and XOR feedback gates, while Xorshift and Xoshiro counts were estimated from their register storage and XOR/shift/rotate logic. For the V-MTJ random number generator, the read/write support circuitry was assumed to require 30 transistors per entropy cell. This 30-transistor estimate was added to the transistor count of the LFSR-inspired conditioning circuit. The MTJ nanopillar area was not included in the lateral CMOS area estimate because the MTJ can be integrated in the back-end-of-line above the CMOS transistor layer. Area estimates were obtained by converting transistor count into an equivalent CMOS footprint using the same technology-node scaling factor for all compared entropy sources.

## 5 Data Availability

The data that supports the findings of this work are available within the article and in the Supplementary Information.

## 6 Acknowledgments

This work was financially supported by the U.S. National Science Foundation under award numbers 2322572 and 2311296., and by the U.S. Department of Energy under award number DE-SC0026325. We thank Canon ANELVA Corporation for part of the magnetic thin film deposition and characterization. ER acknowledges support from D.D. n. 47 del 20 febbraio 2025 - assunzione di ricercatori internazionali post-dottorato: CUP: D53C25000620007. GF and ER also acknowledge support from the PETASPIN association (www.petaspin.com).

## 7 Author Contributions

JA and PKA conceived the idea and designed the experiment. PKA designed the MTJ material stack. NDM and JAK fabricated the devices. JA performed the experiments and data analysis with support from CD. ER and GF performed the macrospin and micromagnetic simulations. JA wrote the manuscript with contributions from the other authors. All authors discussed the results, contributed to the data analysis, and commented on the manuscript. The study was performed under the leadership of PKA.

## 8 Competing Interest

The authors declare no competing interests.

# Supplementary Information

## Shape-Engineered Field-Free Voltage-Controlled Magnetic Tunnel Junction Entropy Source

Jordan Athas[1], Eleonora Raimondo[2], Christian Duffee[1], Noraica Davila Melendez[3], Jordan A. Katine[3], Giovanni Finocchio[4], Pedram Khalili Amiri[1,5*]

[1]Department of Electrical and Computer Engineering, Northwestern University, 2145 Sheridan Road, Evanston, 60208, IL, USA.

[2]Istituto Nazionale di Geofisica e Vulcanologia, Rome, 00143, Italy.

[3]Western Digital Corporation, 5601 Great Oaks Pkwy, San Jose, 95119, CA, USA.

[4]Department of Mathematical and Computer Sciences, Physical Sciences and Earth Sciences, University of Messina, Piazza Pugliatti, Messina, 98166, Italy.

[5]Applied Physics Program, Northwestern University, 2145 Sheridan Road, Evanston, 60208, IL, USA.

*Corresponding author: pedram@northwestern.edu

# Supplementary Note 1: Spintronic RNG comparison

Spintronic entropy sources have been demonstrated using several MTJ operating regimes, including thermally unstable stochastic MTJs, spin-orbit-torque-driven MTJs, CMOS-integrated superparamagnetic MTJs, actuated random telegraph noise in stable perpendicular MTJs, and voltage-controlled MTJ dynamics. Table S1 compares representative demonstrations using RNG-relevant metrics, including the physical entropy source, device dimensions, external-field requirement, throughput, energy per random bit, energy-estimation basis, conditioning or control circuitry, and statistical or application-level validation.

Direct comparison of the reported energy values requires care because different works use different system boundaries. Depending on the implementation, reported values may represent the energy dissipated during an individual MTJ switching event, the energy of an integrated p-bit cell, or the energy of a larger RNG implementation including peripheral circuitry. The corresponding energy basis is therefore explicitly identified in Table S1, and the values should be interpreted as order-of-magnitude comparisons. Values marked with an asterisk (*) were not explicitly reported by the cited work and were estimated from the available experimental operating parameters. For pulse-driven MTJs, device-level write energy was estimated as $E_{write} = V_{write}^2 t_{write}/R_P$, using the reported or figure-extracted parallel-state resistance and write-pulse conditions. For continuously fluctuating superparamagnetic MTJs, energy was instead estimated from the reported circuit power and characteristic fluctuation timescale. Estimated values exclude peripheral circuit energy unless otherwise indicated. Similarly, throughput values were estimated from reported characteristic switching or pulse duration rather than directly demonstrated as a system-level random-bit generation rate.

For the V-MTJ demonstrated in this work, the device-level write energy was estimated using $V_{write} = 2.2$ V, $t_{write} = 10$ ns, and $R_P = 40$ kΩ, giving $E_{write} \approx 1.21$ pJ/bit. Because the tunnel resistance of an MTJ can depend on the applied bias, particularly at the relatively large voltages used for VCMA switching, the experimentally measured bias dependence of the device resistance was considered when evaluating this estimate. As shown by the resistance measurements in Fig. 3, the parallel-state resistance does not exhibit a substantial high-bias reduction. Thus $R_P \approx 40$ kΩ provides a reasonable approximation for estimating the device-level write energy under the operating conditions used for random-bit generation. The reported 1.21 pJ/bit represents the energy dissipated in the MTJ during the write pulse and does not include the energy associated with peripheral readout or digital conditioning.

The comparison further illustrates that high-quality spintronic random-bit generation can require different combinations of device physics and peripheral control. Some implementations employ external magnetic fields, XOR-based conditioning, active feedback, pulse-width modulation, or other control circuitry to maintain the desired stochastic response. In the present work, elliptical shape anisotropy instead provides an internal in-plane anisotropy that enables stochastic V-MTJ operation without an externally applied magnetic field. Residual statistical imperfections are subsequently reduced using lightweight LFSR-inspired conditioning while retaining one output bit per input bit. Table S1 is therefore intended to place the present device architecture within the broader range of spintronic RNG approaches while accounting for differences in operating conditions, energy boundaries, and conditioning strategies.

| Work | Physical Entropy Source | Device Size | External Field | Throughput | Energy / Random Bit | Energy Basis | Conditioning / Control | Validation |
|---|---|---|---|---|---|---|---|---|
| This Work | Shape-engineered elliptical V-MTJ | 80 x 40 nm | No | ~100 Mbps | 1.21 pJ | Device write-energy estimate (V^2t/Rp) | LFSR-inspired conditioning; one output bit per input bit | 97% NIST statistical-test accuracy with 16-bit conditioning; Max-Cut, KL, and Max-K-Cut benchmarks |
| [1] | Stochastic MTJ | 40-80 nm | No | ~1 Mbps | ~2 fJ | Simulated sMTJ p-bit cell | 3T + sMTJ; microcontroller + DAC for p-bit control | Experimental probabilitic computing; integer factorization up to 945 using 8 correlated p-bits |
| [2] | SOT-MTJ (Y-type) | 270 x 110 nm | No | ~25 Mbps | ~50 pJ | Experimental SOT write energy; read energy neglected | XOR pretreatment | >15 kbit RNG; NIST SP 800-22 12/12 tests passed after XOR |
| [3] | Superparamagnetic MTJ | 25 x 100 nm | Yes | ~0.001 Mbps | ~95 nJ* | Estimated full p-bit energy from power; 95 µW total power * ~1 ms dwell | 130-nm CMOS-integrated NMOS + cascode/VTC + inverter | Experimental CMOS-integrated p-bit; voltage-tunable stochastic output |
| [4] | Actuated stocastic pMTJ | 40 nm dia. | No | ~100 Mbps | ~0.8 pJ | Experimental switching-event energy | Alternating-polarity stochastic STT pulses | Tunable RTN; Poisson dwell-time and autocorrelation analysis |
| [5] | V-MTJ | 70 nm dia | Yes | ~100 Mbps | ~2.4 pJ* | Estimated VCMA write energy (V^2t/Rp) | 2-layer XOR conditioning | NIST STS (after XOR); integer facrotization |
| [6] | SOT-MTJ | 150 nm dia | Yes | ~16.7 Mbps | 93.62 pJ | Single-cell TRNG | High-speed readout/post-processing circuit | 100 Mb; NIST SP 800-22 passed |
| [7] | Actuated pMTJ | 50 nm dia | No | ~10.6 Mbps | <19 pJ* | Conservative device-pulse upper-bound estimate | FPGA feedback + XOR | NIST SP 800-22; all tests passed with feedback + XOR |
| [8] | Stochastic STT-MTJ | 40 nm dia | No | ~20 Mbps* | ~3.4 pJ* | Estimated STT write energy from experimental pulse/resistance data | Downcalibration-2 feedback + pulse-width modulation | NIST SP 800-22; 15/15 stable, 13/15 under simualted drift |

**Table S1 Comparison of representative spintronic random number generators.** Reported and estimated device characteristics, operating requirements, throughput, energy, conditioning/control methods, and validation are summarized for representative spintronic RNG and p-bit implementations. Values marked with an asterisk (*) were estimated from operating parameters reported in the corresponding reference rather than explicitly reported by the authors. Energy values correspond to the basis specified in the “Energy Basis” column.

## Supplementary Note 2: Micromagnetic model

Micromagnetic simulations are performed to investigate the dynamics of the free layer (FL) magnetization of the magnetic tunnel junction (MTJ) driven by the voltage-controlled magnetic anisotropy (VCMA). The time evolution of the normalized magnetization vector $\boldsymbol{m} = \boldsymbol{M}/M_S$ is obtained by numerically integrating the Landau-Lifshitz-Gilbert equation:

$$\frac{d\boldsymbol{m}}{dt} = \frac{\gamma_0 M_S}{1 + \alpha_G^2} \left( -\boldsymbol{m} \times \boldsymbol{h}_{eff} - \alpha_G \boldsymbol{m} \times \left( \boldsymbol{m} \times \boldsymbol{h}_{eff} \right) \right), \tag{S2.1}$$

where $\gamma_0$ is the gyromagnetic ratio, $M_s$ is the saturation magnetization, and $\alpha_G$ is the Gilbert damping factor. The effective field $\boldsymbol{h}_{eff}$ includes the demagnetizing field $\boldsymbol{h}_{dmg} = -\boldsymbol{N}_c \boldsymbol{m}$, with $N_c$ being the demagnetizing tensor, the uniaxial perpendicular magnetic anisotropy (PMA) field, and the thermal field $\boldsymbol{h}_{th}$. The PMA contribution is given by $\boldsymbol{h}_{PMA} = \frac{2K_u}{\mu_0 M_S^2} (\boldsymbol{m} \cdot \boldsymbol{u}_k) \, \boldsymbol{u}_k$ where $K_u$ is the PMA constant and $\boldsymbol{u}_k$ defines the easy axis orientation. The thermal fluctuations are included via the stochastic field $h_{th} = \frac{\boldsymbol{\eta}}{M_S} \sqrt{\frac{2\alpha_G k_B T}{\gamma_0 M_s V dt}}$, where $\boldsymbol{\eta}$ is a unit-variance Gaussian random variable, $k_B$ is the Boltzmann constant, $T$ is the temperature, $V$ is the cell volume and $dt$ is the simulation time step. The VCMA effect is modeled as an additional contribution to the z-component of the PMA field:

$$\boldsymbol{h}_{PMA_z} = \left( \frac{2K_u}{\mu_0 M_S^2} - \frac{K_{\mathrm{VCMA}}}{\mu_0 M_S} \right) (\boldsymbol{m} \cdot \boldsymbol{u}_k) \boldsymbol{u}_{k_z}, \tag{S2.2}$$

where $K_{\mathrm{VCMA}}$ (in Tesla) represents the VCMA amplitude and depends on the applied voltage bias $V_b$ through the expression $K_{\mathrm{VCMA}} = 2\xi V_b / M_S t_{FL} t_{ox}$, where $\xi$ is the linear VCMA coefficient, and $t_{FL}$ and $t_{ox}$ are the thickness of the FL and insulator, respectively. The simulation parameters are summarized in Table I. All simulations are performed at room temperature, T = 300 K.

| Parameter | Description | Value |
|---|---|---|
| $M_S$ | Saturation magnetization | $1.05\ \text{MA/m}$ |
| $K_u$ | Interfacial PMA amplitude | $0.68\ \text{MJ/m}^3$ |
| $u_k$ | Interfacial PMA versor | $(0,0,1)$ |
| $\alpha_G$ | Gilbert damping | $0.1$ |
| $\gamma_0$ | Gyromagnetic ratio | $0.221\ \text{Mm/(A s)}$ |
| $d_x \times d_y$ | MTJ cross-section size | $(80 \times 40)\ \text{and}\ (50 \times 50)\ \text{nm}^2$ |
| $t_{FL}$ | Free layer thickness | $1.6\ \text{nm}$ |
| $N_c$ | Demagnetizing tensor (*x,y,z*)-component | $80 \times 40$<br>$\rightarrow (0.02492, 0.06131, 0.91377)$<br>$50 \times 50$<br>$\rightarrow (0.04460, 0.04460, 0.91080)$ |
| $T$ | Temperature | $300\ \text{K}$ |
| $dt$ | Integration time | $10^{-4}\ \text{ns}$ |
| $t$ | Simulation time | $20\ \text{ns}$ |

**Table S2** Micromagnetic simulation parameters.

## Supplementary Note 3: Macrospin magnetization dynamics

To clarify the geometry-dependent switching regimes observed in the simulated phase maps, we examined representative macrospin magnetization trajectories for elliptical and circular V-MTJs at selected pulse conditions. In the main text, the switching probability phase maps show that the 80 x 40 nm elliptical V-MTJ exhibits a distinct precessional band under field-free operation, whereas the 50 nm circular V-MTJ transitions more gradually toward stochastic switching without a comparable precessional regime. The trajectory plots in this section provide the corresponding time-domain magnetization dynamics and illustrate how the device geometry modifies the relaxation pathway during VCMA-induced reduction of PMA.

For the elliptical device, the uniaxial in-plane shape anisotropy defines a preferred in-plane axis that guides the magnetization after the PMA barrier is suppressed. At lower voltage, the magnetization rapidly relaxes toward the in-plane direction, and at higher voltage, both in-plane and out-of-plane precessional components are observed. In contrast, the circular device remains approximately rotationally symmetric within the film plane and does not provide a geometry-defined uniaxial in-plane axis. As a result, the circular device trajectories primarily show precession about the out-of-plane direction rather than the field-free in-plane precessional pathway observed in the elliptical geometry. These simulations support the interpretation that elliptical shape engineering replaces the role of an externally applied in-plane field by providing an internal symmetry-breaking axis for field-free VCMA switching.

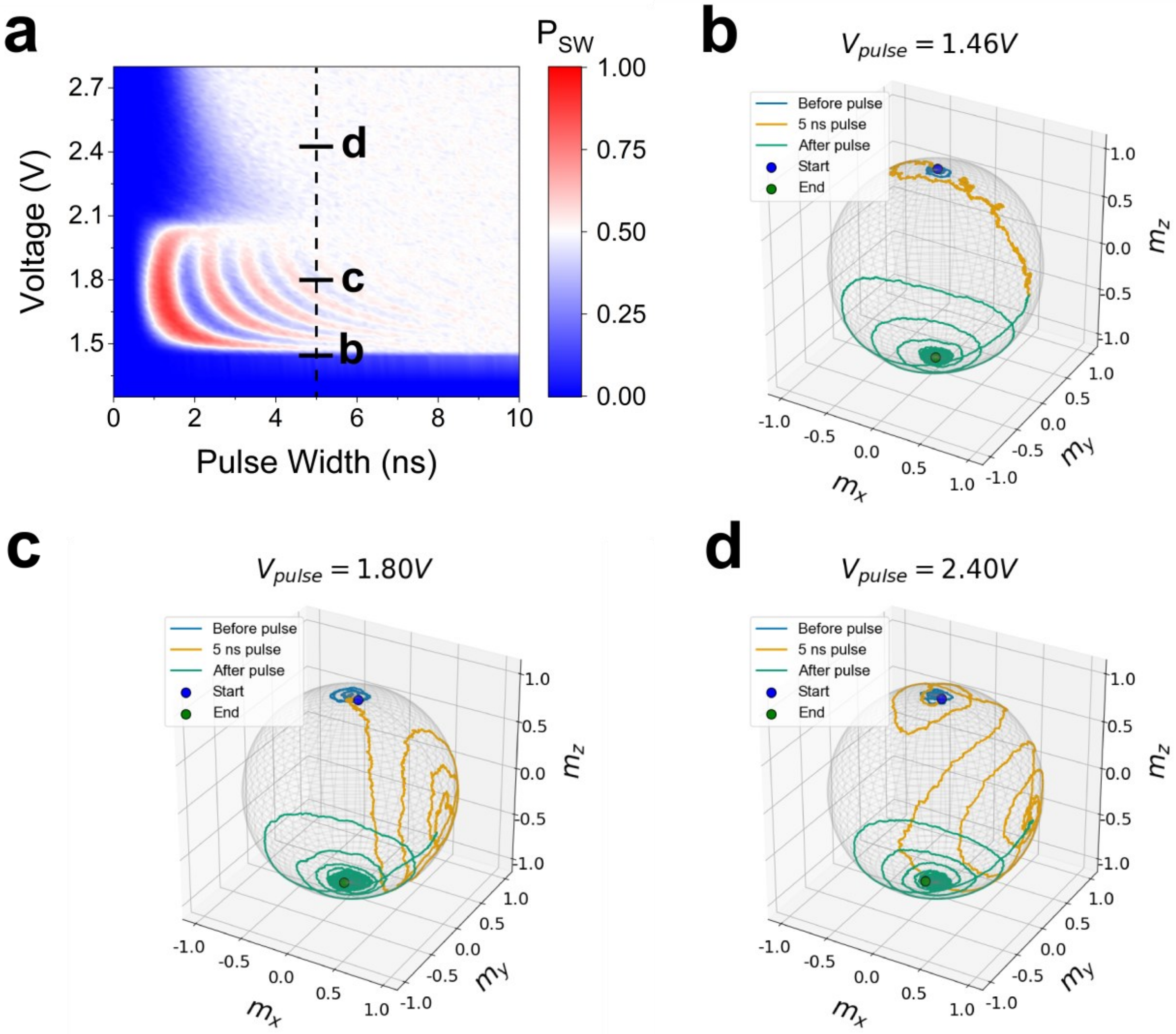

**Fig. S1 Magnetization dynamics of a simulated elliptical V-MTJ. a** Simulated switching probability as a function of pulse duration and VCMA-induced anisotropy modulation for an 80 x 40 nm elliptical device. The phase map exhibits precessional bands within the voltage range of 1.5 V to 2 V. **b** Representative magnetization trajectories for the device with a pulse duration of 5 ns and a voltage of 1.46 V. Quick relaxation into the in-plane configuration can be observed. **c** Representative magnetization trajectories for the device with a pulse duration of 5 ns and a voltage of 1.80 V. A clear in-plane precession about the x-axis can be observed. **d** Representative magnetization trajectories for the device with a pulse duration of 5 ns and a voltage of 2.4 V. Both an out-of-plane and in-plane precessional pathway can be observed.

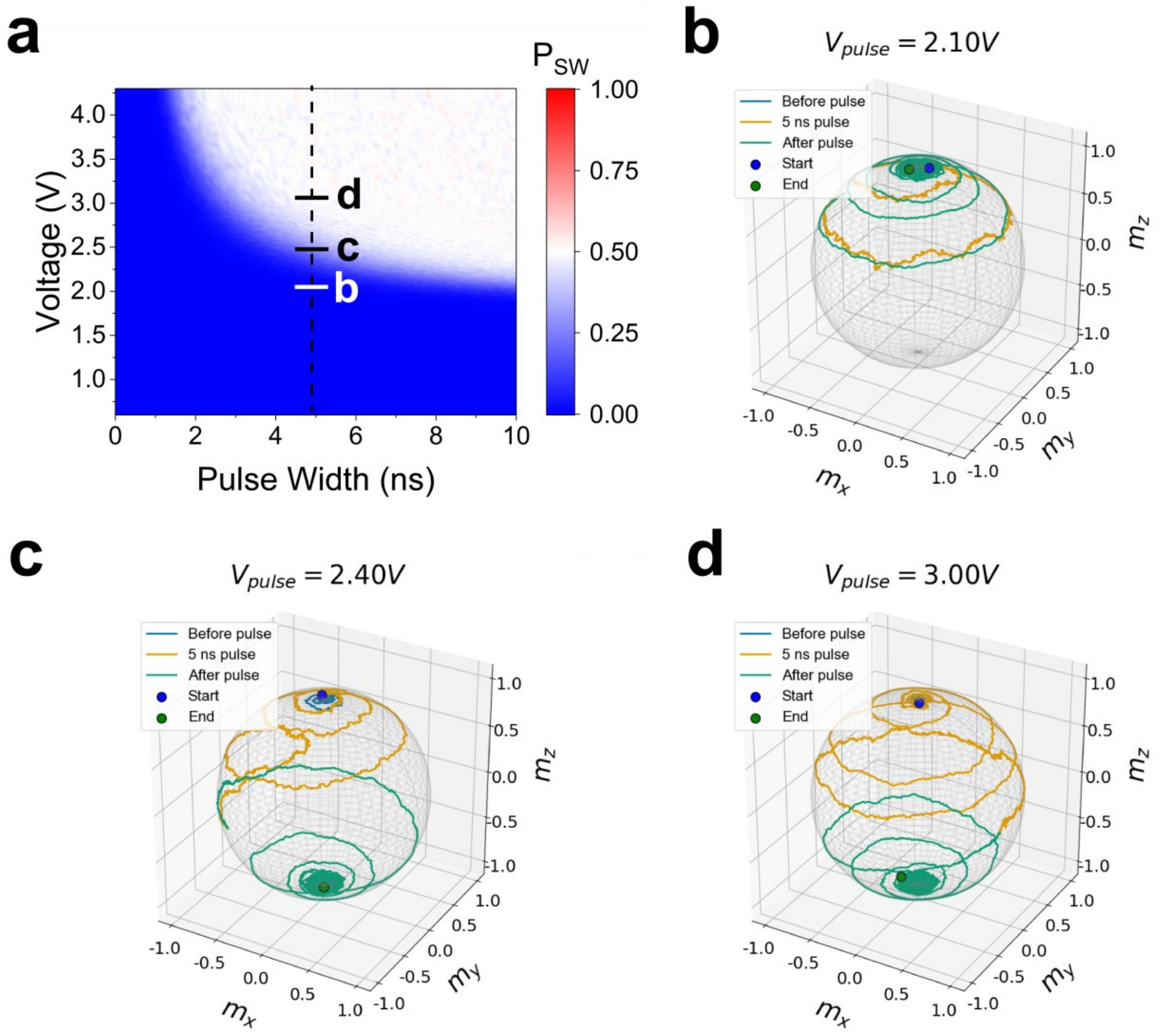

**Fig. S2 Magnetization dynamics of a simulated circular V-MTJ. a** Simulated switching probability as a function of pulse duration and VCMA-induced anisotropy modulation for a 50 nm circular device. The phase map’s lack of a precessional regime reflects the absence of a geometry-defined uniaxial in-plane anisotropy. **b-d** Representative magnetization trajectories for the device with a pulse duration of 5 ns and a voltage of 2.1 V, 2.4 V, and 3.0 V, respectively. Only precessional dynamics about the out-of-plane direction can be observed.

## Supplementary Note 4: Analytical macrospin limit for the circular V-MTJ

To further analyze the geometry-dependent switching dynamics, we consider the deterministic macrospin limit of an ideal circular V-MTJ under zero applied magnetic field. The magnetization dynamics follow the same LLG equation used in the micromagnetic simulations,

$$\frac{d\boldsymbol{m}}{dt} = \frac{\gamma_0 M_S}{1+\alpha_G^2}\left(-\boldsymbol{m} \times \boldsymbol{h}_{eff} - \alpha_G \boldsymbol{m} \times \left(\boldsymbol{m} \times \boldsymbol{h}_{eff}\right)\right), \tag{S4.1}$$

where $\boldsymbol{m}$ is the normalized magnetization, $M_S$ is the saturation magnetization, $\gamma_0$ is the gyromagnetic ratio, $\alpha_G$ is the Gilbert damping factor, and $\boldsymbol{h}_{eff}$ is the normalized effective magnetic field, as defined in Supplementary Note 2.

For an ideal circular free layer, the in-plane demagnetization factors are equal, $N_x = N_y$, such that there is no preferred in-plane axis. Under zero applied magnetic field and neglecting thermal fluctuations, the effective perpendicular anisotropy field vanishes when the voltage-induced reduction in PMA exactly compensates the perpendicular demagnetization contribution. However, when the effective perpendicular anisotropy is further reduced below zero, the magnetization favors an in-plane orientation and experiences a nonzero effective field that remains rotationally symmetric about the out-of-plane axis.

The angular dynamics can consequently be expressed in terms of the polar angle $\theta$, measured from the $+z$ direction. In this rotationally symmetric limit, the effective field responsible for the magnetization torque is directed along the perpendicular axis and is proportional to the out-of-plane magnetization component, $m_z = \cos\theta$. The precessional torque causes rotation about the perpendicular axis without changing the polar angle, whereas the damping torque governs the evolution of $\theta$. Projecting the damping term of Eq. S4.1 onto the polar direction therefore gives

$$\frac{d\theta}{dt} = -\frac{\alpha_G \gamma_0 M_S}{1+\alpha_G^2} h_{k,eff} \sin\theta \cos\theta, \tag{S4.2}$$

where $h_{k,eff}$ represents the voltage-dependent normalized effective perpendicular anisotropy field. This effective field includes the voltage-dependent perpendicular magnetic anisotropy contribution described by $K_u$ in Supplementary Note 2, together with the perpendicular demagnetization contribution. The negative sign in Eq. S4.2 follows from the damping torque in Eq. S4.1. When the applied voltage suppresses the perpendicular anisotropy sufficiently such that the in-plane orientation becomes energetically favored, $h_{k,eff} < 0$. For an initial magnetization in the upper hemisphere ($0 < \theta < \pi/2$), this gives $\frac{d\theta}{dt} > 0$, corresponding to relaxation toward the in-plane orientation. Equation S4.2 can then be written as

$$\frac{d\theta}{\sin\theta \cos\theta} = \frac{\alpha_G \gamma_0 M_S |h_{k,eff}|}{1+\alpha_G^2} dt. \tag{S4.3}$$

Integrating from an initial angle $\theta_0$ gives

$$\ln \frac{\tan \theta(t)}{\tan \theta_0} = \frac{\alpha_G \gamma_0 M_S |h_{k,eff}|}{1 + \alpha_G^2} t, \tag{S4.4}$$

and therefore

$$\tan \theta(t) = \tan \theta_0 \exp \left( \frac{\alpha_G \gamma_0 M_S |h_{k,eff}|}{1 + \alpha_G^2} t \right). \tag{S4.5}$$

Equation S4.5 shows that, in the deterministic circular macrospin limit, the magnetization approaches the in-plane orientation, $\theta = \pi/2$, asymptotically. For a constant negative effective perpendicular anisotropy coefficient during the voltage pulse and initial angle ($0 < \theta < \pi/2$), $\tan \theta(t)$ remains finite for any finite pulse duration, and the magnetization does not reach exactly $\theta = \pi/2$. Thermal fluctuations, which are included in the micromagnetic simulations but omitted from this analytical limit, perturb this ideal trajectory and enable finite-time stochastic evolution near the in-plane region. The circular device therefore provides a useful limiting case in which the deterministic approach toward the in-plane state is governed by damping, while thermal fluctuations contribute to stochastic evolution in the absence of a geometry-defined in-plane axis.

The elliptical geometry breaks this rotational symmetry because $N_x \neq N_y$, introducing a uniaxial in-plane shape anisotropy and an associated geometry-dependent effective field. The resulting torque modifies the simple damping-driven trajectory of the circular limit and supports precessional magnetization dynamics during VCMA-induced suppression of the perpendicular anisotropy. This distinction is consistent with the micromagnetic phase maps in Fig. 2, where the elliptical device exhibits a field-free precessional regime and reaches balanced stochastic switching at shorter pulse durations than the circular device. The fixed-area simulations in Supplementary Note 6 show that increasing the aspect ratio produces more closely spaced oscillatory bands in switching probability, consistent with higher-frequency precessional dynamics arising from increased in-plane shape anisotropy.

# Supplementary Note 5: Micromagnetic simulation results

Micromagnetic simulations were performed for both elliptical (80 × 40 nm) and circular (50 nm) devices under nearly identical conditions as the macrospin model. To clearly resolve precessional dynamics, the initial perpendicular anisotropy was set slightly higher than in the baseline simulations.

As shown in Fig. S3, the elliptical device (a) reaches ~50% switching probability at shorter pulse widths than the circular (b) device, indicating faster relaxation. The micromagnetic trajectories further show clear precessional motion in the elliptical geometry, consistent with effective in-plane anisotropy. This behavior is absent in the circular device, confirming that the elliptical shape introduces a preferred in-plane axis that enables faster, more symmetric switching.

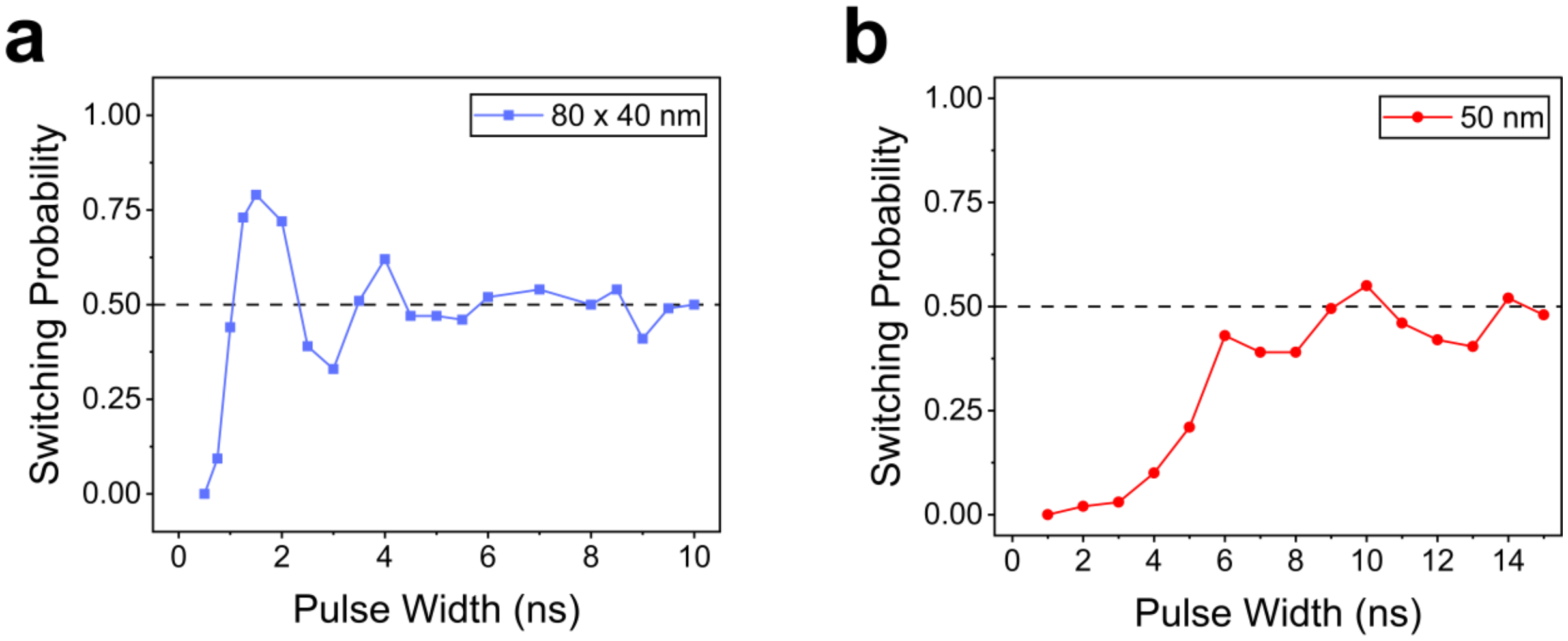

**Fig. S3 Micromagnetic geometry-dependent switching probabilities. a** Micromagnetic simulation of an elliptical (80 × 40 nm) and **b** circular (50 nm) V-MTJ’s switching probabilities under various pulse durations at a fixed voltage of 2.4V.

## Supplementary Note 6: Effect of aspect ratio at constant device area

To isolate the influence of lateral shape anisotropy from differences in free layer area and magnetic volume, additional micromagnetic simulations were performed in which the device aspect ratio was systematically varied while maintaining an approximately constant lateral area. Fig. S4a shows a 57 x 57 nm circular device with an aspect ratio of 1:1, Fig. S4b shows a 63 x 50 nm elliptical device with an approximate aspect ratio of 1.25:1, Fig. S4c shows a 69 x 46 nm elliptical device with an aspect ratio of 1.5:1, and Fig. S4d shows an 80 x 40 nm elliptical device with an aspect ratio of 2:1. Small differences in area between the simulated geometries arise from the 1 nm dimensional resolution of the simulations. All other material parameters were held constant.

The circular geometry in Fig. S4a represents the rotationally symmetric limit described analytically in Supplementary Note 4, for which $N_x = N_y$ and no geometry-defined in-plane anisotropy axis is present. Increasing the aspect ratio progressively breaks this in-plane rotational symmetry, such that $N_x \neq N_y$, and increases the uniaxial in-plane shape anisotropy. The fixed-area comparison therefore provides a numerical extension of the analytical circular-device limit while isolating the influence of lateral geometry from changes in device area and magnetic volume.

For each geometry, the switching probability was calculated as a function of applied voltage and pulse duration. At each voltage-duration condition, 1,000 voltage pulses were simulated with the free-layer magnetization initialized in the $+z$ orientation, and the switching probability was determined as the fraction of trials that relaxed to the $-z$ orientation following the voltage pulse. The circular device in Fig. S4a exhibits no pronounced oscillatory dependence of switching probability on pulse duration. As the aspect ratio increases in Figs. S4b-d, oscillatory bands progressively emerge and become more closely spaced, indicating an increase in the precessional frequency with increasing aspect ratio.

Because the area and magnetic volume are approximately conserved across these simulations, the systematic evolution of the switching dynamics cannot be attributed to the larger area of the experimentally studied elliptical device relative to the circular device. Instead, the progression from the rotationally symmetric circular limit to increasingly elliptical geometries systematically strengthens the shape-induced in-plane anisotropy. This additional anisotropy modifies the magnetization trajectory during voltage-induced suppression of the effective perpendicular anisotropy, producing increasingly rapid precessional dynamics.

The influence of aspect ratio is also evident at the experimentally relevant pulse duration of 10 ns. As the aspect ratio increases from 1:1 to 2:1, the $\approx 0.5$ switching probability regime is reached at progressively lower applied voltages. These fixed-area simulations therefore demonstrate that increasing the in-plane aspect ratio enhances the field-free stochastic switching dynamics independently of changes in free-layer area or magnetic volume, supporting the role of shape-induced in-plane anisotropy in the improved field-free operation of the elliptical V-MTJ.

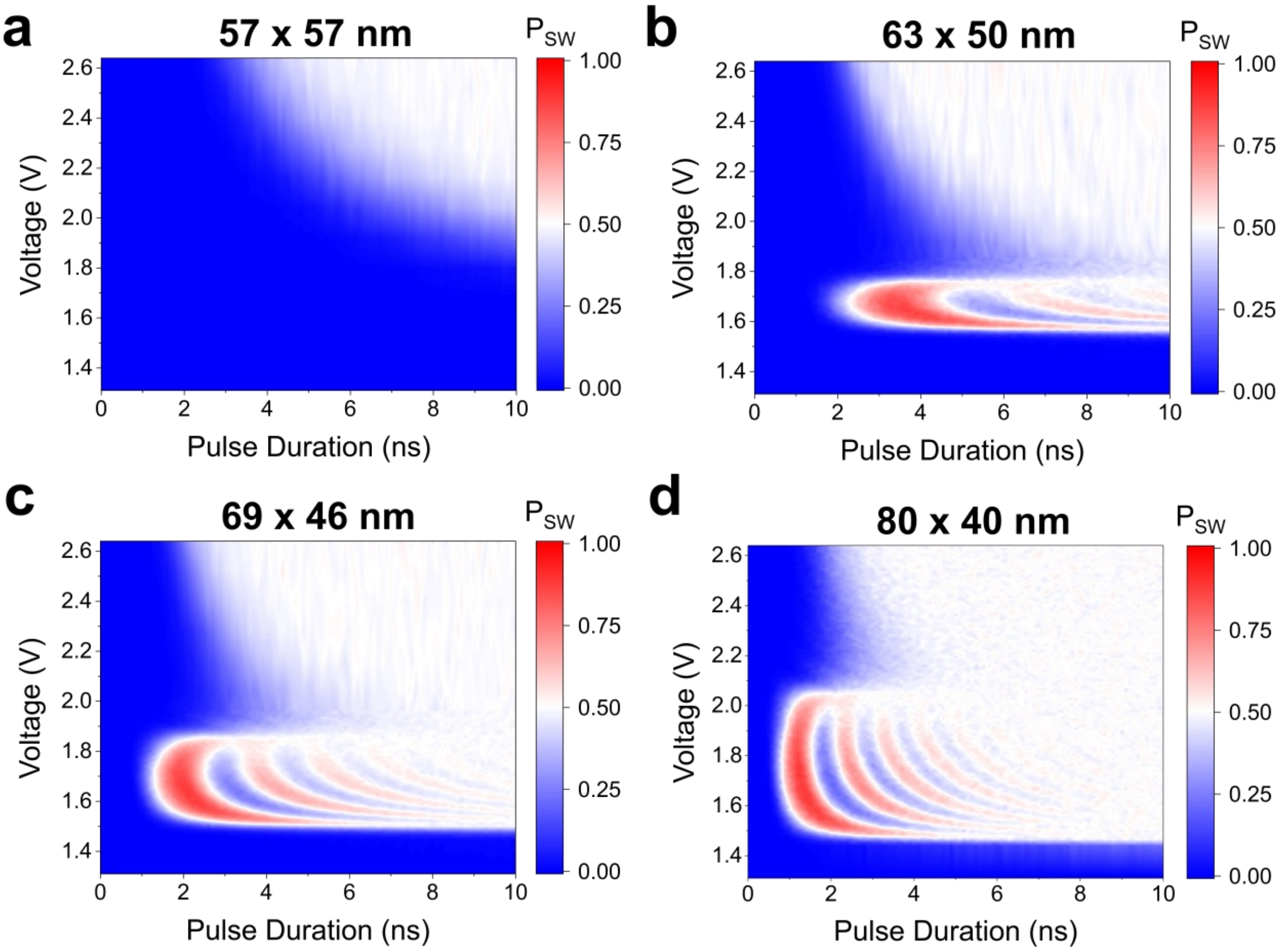

**Fig. S4 Effect of device aspect ratio on voltage-driven switching dynamics at fixed area.** Switching probability as a function of applied voltage and pulse duration for **a** a 57 x 57 nm circular V-MTJ (aspect ratio 1:1), **b** a 63 x 50 nm elliptical V-MTJ (aspect ratio 1.25:1), **c** a 69 x 46 nm elliptical V-MTJ (aspect ratio 1.5:1), and **d** an 80 x 40 nm elliptical V-MTJ (aspect ratio 2:1). Switching probability at each voltage duration condition was calculated from 1,000 trials initialized in the $+z$ state. The lateral area is approximately constant across all four geometries, with small differences arising from the 1 nm dimensional resolution of the simulations. Increasing aspect ratio increases the precessional frequency and enables the switching probability ≈ 0.5 regime to be reached at lower applied voltage for a 10 ns pulse.

## Supplementary Note 7: Experimental characterization of V-MTJ dimensions

To verify the fabricated device geometries and determine their lateral dimensions, the V-MTJs were characterized using top-view scanning electron microscopy (SEM) and electrical estimates based on the measured RA product. Fig. S5a shows a representative elliptical V-MTJ with SEM-estimated dimensions of approximately 98 x 54 nm, confirming that the fabricated device retains a clear elliptical geometry. Fig. S5b shows a representative circular V-MTJ with an estimated diameter of 59 nm.

The resistance-area (RA) product was characterized using film-level current-in-plane-tunneling (CIPT) measurements and electrical measurements of patterned V-MTJs. For the patterned devices, RA was extracted by fitting the parallel-state resistance and resistance difference as functions of inverse electrical junction area. Based on these characterizations, an RA product of approximately $160\ \Omega \cdot \mu m^2$ was used to estimate the effective electrical junction areas from the measured parallel-state resistances.

To provide a population-level estimate of device dimensions, the effective junction area was additionally calculated from the measured parallel resistance and RA product for each of the surveyed devices. Fig. S5c shows the resulting dimension distributions, with the circular devices centered at approximately 62 nm in diameter and the elliptical devices centered at approximately 48 nm and 97 nm along the minor and major axes, respectively. These electrically estimated dimensions are consistent with the representative SEM measurements. Together, the two independent measurements confirm that the fabricated V-MTJs retain distinct circular and elliptical geometries and provide consistent estimates of their lateral dimensions.

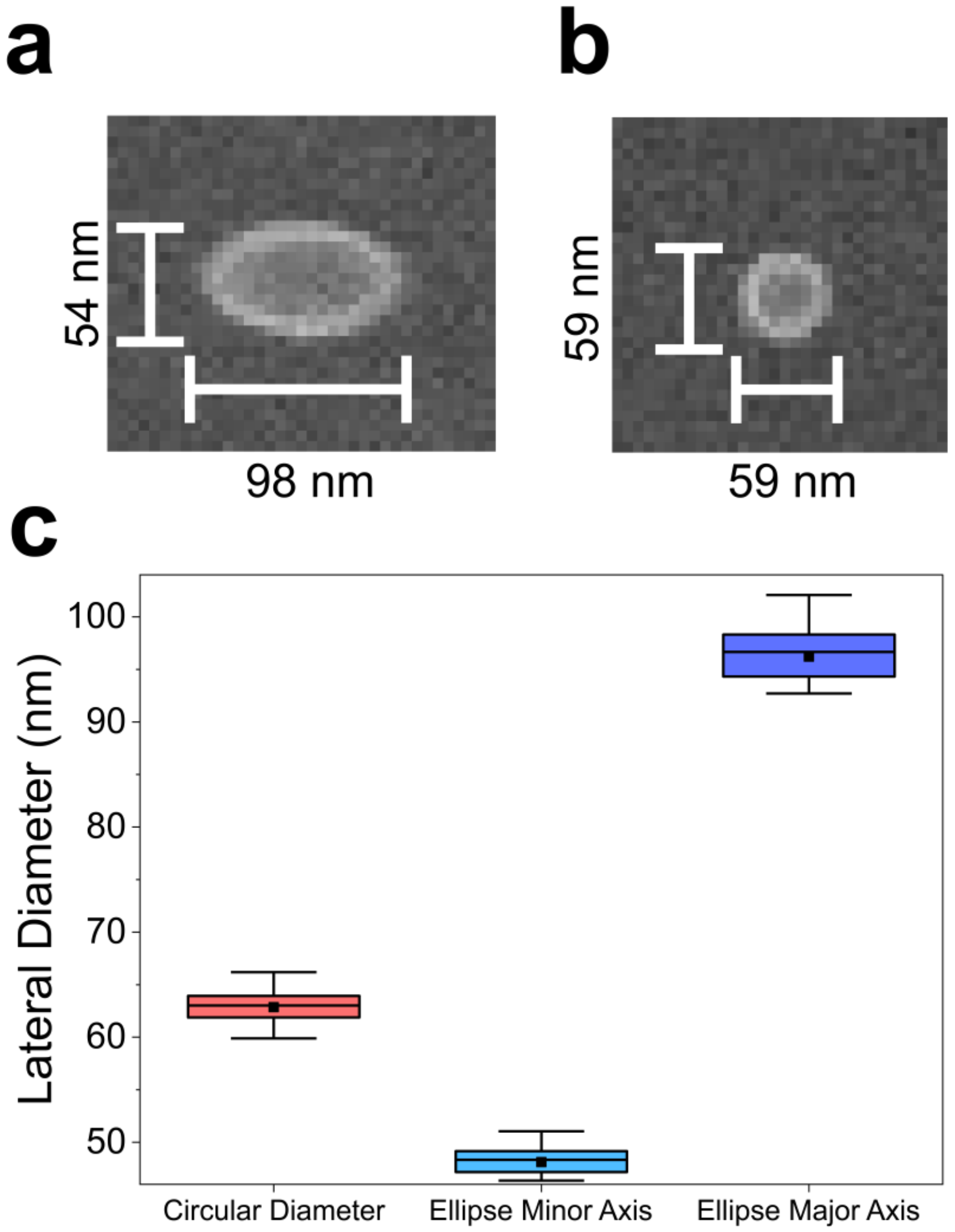

**Fig. S5 Experimental characterization of fabricated V-MTJ dimensions.** Top-view SEM images of representative **a** elliptical and **b** circular V-MTJs. The approximate dimensions extracted from the SEM images are 98 x 54 nm for the elliptical device and 59 nm in diameter for the circular device. White marks indicate the dimensions used for the SEM estimates. **c** Distribution of electrically estimated lateral dimensions obtained from the measured RA product across 20 paired circular and elliptical V-MTJs. The electrically estimated dimensions are centered at approximately 62 nm for the circular diameter and 48 nm and 97 nm for the elliptical minor and major axes, respectively, in good agreement with the representative SEM measurements.

# Supplementary Note 8: Population-level magnetic transport characterization

To assess device-to-device variation in the V-MTJs used for bitstream generation, the coercive field ($H_c$), hysteresis loop offset field ($H_{offset}$), and TMR were characterized across the available elliptical and circular device populations (Fig. S6). Both geometries exhibit comparable ranges of $H_c$ and TMR, indicating broadly similar perpendicular magnetic stability and magnetoresistive characteristics across the devices used for RNG measurements. The elliptical devices exhibit a median $H_c$ of approximately 165 Oe, compared with approximately 185 Oe for the circular devices, while both populations exhibit TMR values centered near 130%.

A finite $H_{offset}$ is observed in both geometries, indicating residual internal magnetic bias associated with the reference layer stray field and dipolar coupling. The elliptical devices exhibit a median $H_{offset}$ of -20 Oe, compared with -35 Oe for the circular devices. Thus, residual internal fields are not negligible and may contribute to device-to-device variations in switching probability and departures from the ideal value of 0.5. However, these offsets are present in both device populations and are substantially smaller than the coercive-field scale. Together with the geometry-dependent in-plane field response described in the main text, these measurements indicate that residual magnetic bias alone does not account for the systematic differences in stochastic switching observed between the elliptical and circular V-MTJs.

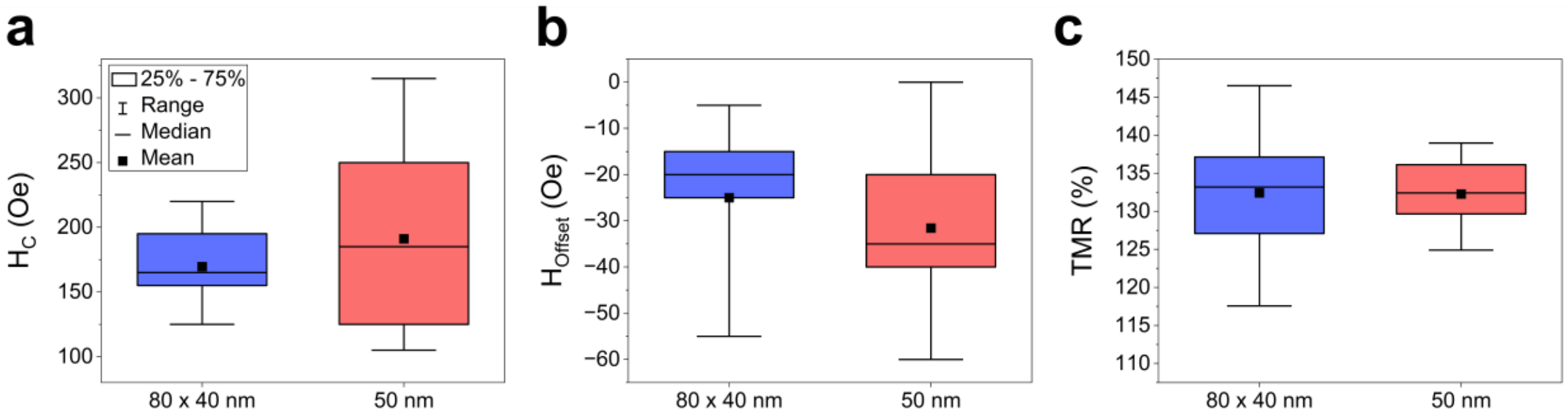

**Fig. S6 Population-level magnetic and transport characteristics of V-MTJs used for bitstream generation.** **a** Distribution of coercive field, $H_c$, for elliptical and circular V-MTJs. **b** Distribution of hysteresis loop offset field, $H_{offset}$, quantifying residual internal magnetic bias. **c** Distribution of TMR. Boxes indicate the $25^{th}$-$75^{th}$ percentile range, horizontal lines indicate the median, and squares indicate the mean. Measurements include all the available devices used for subsequent bitstream generation.

# Supplementary Note 9: Temperature dependence of stochastic switching

To evaluate the influence of thermal fluctuations on the field-free stochastic switching dynamics, the switching probability was simulated as a function of temperature for the 80 x 40 nm elliptical and 50 nm circular V-MTJs under otherwise identical operating conditions. At each temperature, 1,000 voltage pulses of 2.2 V and 10 ns were simulated, and the switching probability was calculated as the fraction of trials that relaxed into the reverse perpendicular state.

Fig. S7 shows a pronounced difference in the temperature dependence of the two geometries. For the circular V-MTJ, switching probability increases progressively with temperature, approaching 0.5 as the thermal fluctuations increase. This behavior is consistent with the rotationally symmetric circular-device limit described in Supplementary Note 4, in which no geometry-defined in-plane anisotropy axis is present.

In contrast, the elliptical V-MTJ reaches switching probability $\approx$ 0.5 at low finite temperature and remains near 0.5 over the entire simulated temperature range. This reduced sensitivity to the magnitude of the thermal fluctuations is consistent with the uniaxial in-plane shape anisotropy providing a geometry-defined dynamical pathway once the perpendicular anisotropy is suppressed. Thermal fluctuations remain necessary to produce stochastic variation between individual trajectories, but the subsequent dynamics are less dependent on the magnitude of the thermal fluctuations than in the circular geometry. At $T = 0$ K, the stochastic thermal field vanishes and identically initialized simulations follow the same deterministic trajectory.

These simulations indicate that the shape-engineered elliptical V-MTJ maintains stochastic switching with probability near 0.5 over a substantially broader temperature range than the circular control under the simulated operating conditions.

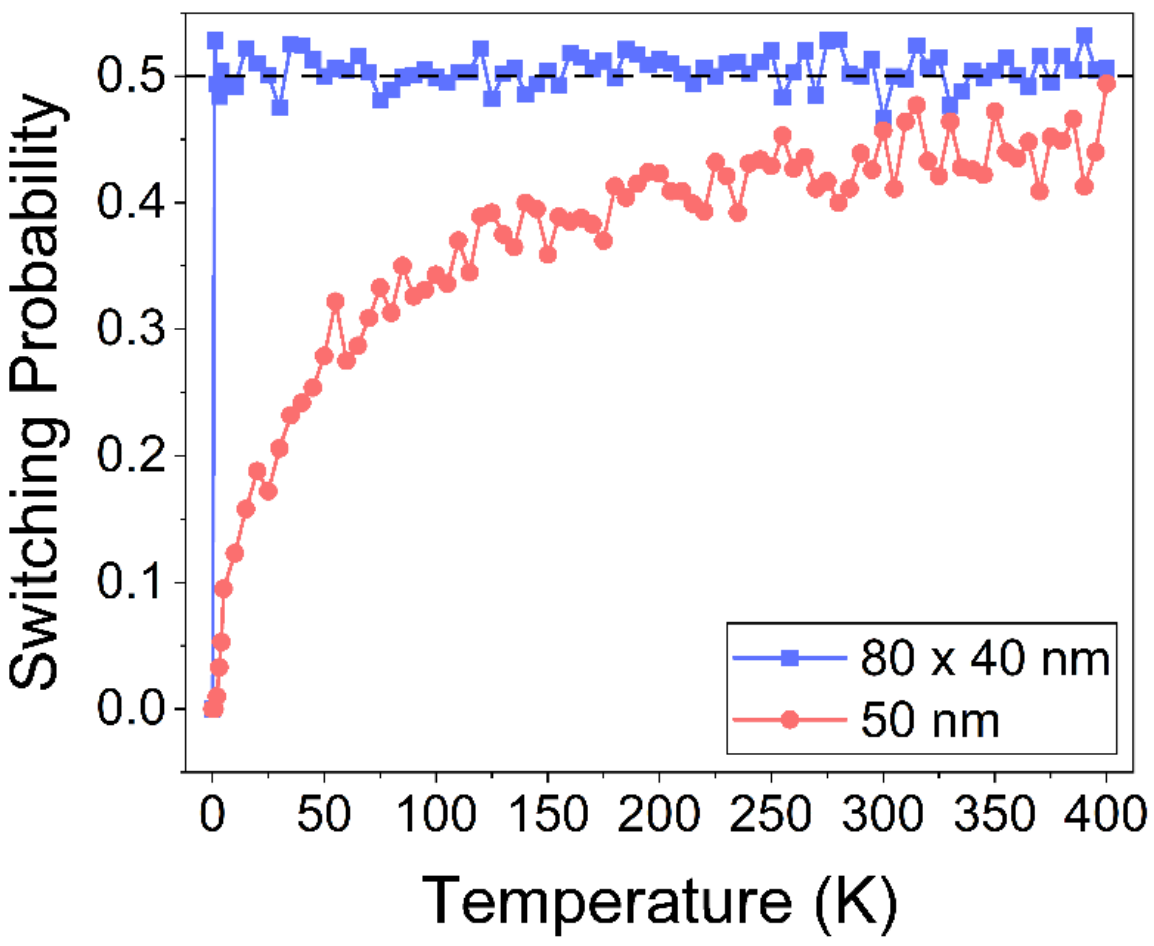

**Fig. S7 Temperature dependence of field-free stochastic switching.** Switching probability as a function of temperature for the 80 x 40 nm elliptical and 50 nm circular V-MTJs under identical simulated operating conditions. The elliptical device maintains $P_{SW} \approx 0.5$ across the entire finite-temperature range, while the circular device exhibits a stronger temperature dependence and gradually approaches $P_{SW} \approx 0.5$ with increasing temperature.

# Supplementary Note 10: Raw bitstream entropy and temporal correlation analysis

To characterize the statistical quality of the physical entropy source independently of post-processing, the raw bitstreams generated by each circular and elliptical V-MTJ were analyzed prior to the LFSR conditioning. All available bits from each measured sequence were included in the analysis. The raw bitstreams were characterized in terms of Shannon entropy, marginal min-entropy, first-order conditional min-entropy, and temporal autocorrelation.

For a binary sequence containing $N_0$ zeros and $N_1$ ones, with total sequence length $N = N_0 + N_1$, the empirical probabilities of the two output states are

$$p_0 = \frac{N_0}{N}, \quad p_1 = \frac{N_1}{N}. \tag{S10.1}$$

The Shannon entropy of the binary output distribution was calculated as

$$H(X) = -p_0 \log_2(p_0) - p_1 \log_2(p_1) \tag{S10.2}$$

with terms containing $p_i = 0$ taken as zero. For a binary source, $H(X)$ ranges from 0 to 1 per bit output, with $H(X) = 1$ corresponding to an equiprobable marginal distribution, $p_0 = p_1 = 0.5$.

The marginal min-entropy was calculated as

$$H_{min}(X) = -\log_2[\max(p_0, p_1)]. \tag{S10.3}$$

Unlike Shannon entropy, min-entropy is determined by the most probable output and therefore provides a conservative measure of single-bit unpredictability associated with imbalance in the marginal output distribution. An unbiased binary source has $H_{min}(X) = 1$, whereas increasingly biased output distributions result in lower marginal min-entropy.

To additionally account for first-order temporal dependence, transition probabilities between consecutive bits were calculated from the measured sequences. The conditional probabilities were defined as

$$P(j|i) = \frac{N_{ij}}{N_{i0}+N_{i1}}, \tag{S10.4}$$

where $N_{ij}$ is the number of observed transitions from state $i$ to state $j$, with $i, j \in \{0,1\}$. Thus, the four measured transition probabilities are $P(0|0), P(0|1), P(1|0)$, and $P(1|1)$.

The optimal first-order conditional min-entropy was then calculated as

$$H_{min}(X_n|X_{n-1}) = -\log(P_{guess}). \tag{S10.5}$$

This quantity measures the empirical unpredictability of the next output when the preceding output is available to an observer. Consequently, a bitstream may exhibit high marginal entropy while having lower conditional min-entropy if successive outputs are temporally dependent. The reported quantity represents an empirical first-order conditional min-entropy and is not intended as a formal entropy-rate estimate under NIST SP 800.

Temporal correlations were further characterized using the normalized autocorrelation coefficient. For a binary sequence $x_n$, the autocorrelation at the lag $k$ was calculated as

$$\rho(k) = \frac{\langle (x_n - \bar{x}) | (x_{n+k} - \bar{x}) \rangle}{\sigma_x^2}. \tag{S10.6}$$

Here, the mean ($\bar{x}$) and variance ($\sigma_x^2$) are calculated over the complete bitstream, and lag ($k$) denotes the number of output bit positions separating two samples. Thus, ($k = 1$) corresponds to consecutive bits while ($k = 10$) corresponds to bits separated by 10 positions. Autocorrelation was evaluated for lags ($k = 1$) to ($k = 100$) for each device.

## Supplementary Note 11: Max-*K*-Cut p-dit formulation

A p-dit computing scheme was used to solve the Max-*K*-Cut problem with $K = 6$. The general update scheme follows the approach described in Re. 39 of the main text. This work presents the first case of using a p-dit scheme to solve a multidimensional Max-K-Cut problem. Eq. S11.1 shows the $J$ matrix and Eq. S11.2 the $h$ vector derivation for a generalized graph undergoing a multidimensional Max-*K*-Cut.

$$J_{ij}^{ab} = \begin{cases} +1, \; a \neq b \wedge connected \; in \; graph \\ -1, \; a = b \wedge connected \; in \; graph \\ 0 \; otherwise \end{cases} \tag{S11.1}$$

$$h_i^a = 0 \tag{S11.2}$$

Here, $a$ is the dimension of p-dit $i$ and $b$ is the dimension of p-dit $j$. During each p-dit update, the algorithm evaluates the local energy $E_i(q,t)$ associated with assigning node $i$ to each candidate state $q \in \{1,2,\ldots,K\}$, while holding the other node assignments fixed. These local energies are converted into normalized Boltzmann probabilities,

$$P_i(q,t) = \frac{exp[-E_i(q,t)/T]}{\sum_{\ell=1}^{K} \exp[-E_i(\ell,t)/T]}, \tag{S11.3}$$

where $\ell$ indexes all candidate p-dit states. The next p-dit state is then selected by comparing a random number from the measured bitstream with the cumulative probability distribution:

$$s_i(t+1) = q \quad \text{if} \quad \sum_{\ell=1}^{q-1} P_i(\ell,t) \leq r_{uni}(0,1) \leq \sum_{\ell=1}^{q} P_i(\ell,t) \tag{S11.4}$$

Thus, the RNG output directly determines which state is selected during each stochastic p-dit update.